\documentclass[12pt]{article}
\usepackage{amssymb}
\usepackage{amsmath}
\usepackage{bm}
\usepackage{a4}
\usepackage{graphicx}
\usepackage{comment}
\usepackage{color}
\usepackage{hyperref}
\usepackage{listings}%
\usepackage{mathrsfs}%

\newcommand{\RR}{\mathbb{R}}

\newcommand{\NN}{\mathbb{N}}

\def\1{{\bf 1}}
\def\0{{\bf 0}}
\def \C {{\cal C}}

\def \I {{\cal I}}
\def \U {{\cal U}}

\def \xip {\xi_{{\scriptscriptstyle +}}}
\newcommand{\uxi}{\underline{\xi}}
\newcommand{\ouxi}{\bar{\underline{\xi}}}
\newcommand{\sm}{s_{{\scriptscriptstyle -}}}
\def \sp {s_{{\scriptscriptstyle +}}}
\newcommand{\spm}{s_{{\scriptscriptstyle \pm}}}

\newcommand{\smm}{s_{{\scriptscriptstyle m}}}
\newcommand{\sM}{s_{{\scriptscriptstyle M}}}
\newcommand{\ospm}{\bar s_{{\scriptscriptstyle \pm}}}
\newcommand{\osmm}{\bar s_{{\scriptscriptstyle m}}}
\newcommand{\osM}{\bar s_{{\scriptscriptstyle M}}}

\newcommand{\Be}{{\bm \epsilon}}
\newcommand{\Bep}{{\bm \epsilon}^{\scriptscriptstyle \perp}}

\newcommand{\bi}{\mathbf{i}}
\newcommand{\bj}{\mathbf{j}}
\newcommand{\bk}{\mathbf{k}}
\newcommand{\bjc}{{\bm j}}

\newcommand{\hs}{\hat s}

\newcommand{\hze}{\hat  z_e}

\newcommand{\bx}{{\bm x}}
\newcommand{\bxp}{{\bm x}^{\scriptscriptstyle \perp}}
\newcommand{\bX}{{\bm X}}

\newcommand{\bu}{{\bm u}}
\newcommand{\bup}{{\bm u}^{\scriptscriptstyle \perp}}

\newcommand{\hbup}{\hat {\bf u}^{\scriptscriptstyle \perp}}
\newcommand{\bv}{{\bm v}}

\newcommand{\Bap}{{\bm \alpha}^{\scriptscriptstyle \perp}}
\newcommand{\bb}{{\bm \beta}}

\newcommand{\BD}{{\bm \Delta}}

\newcommand{\bE}{{\bm E}}
\newcommand{\bEp}{{\bm E}^{\scriptscriptstyle \perp}}
\newcommand{\bB}{{\bm B}}

\newcommand{\bA}{{\bm A}}
\newcommand{\bAp}{{\bm A}\!^{\scriptscriptstyle \perp}}
\newcommand{\bjp}{{\bm j}^{\scriptscriptstyle \perp}}

\newcommand{\Bp}{{\bm p}}

\newcommand{\DM}{\Delta_{{\scriptscriptstyle M}}}
\newcommand{\Dm}{\Delta_{{\scriptscriptstyle m}}}
\newcommand{\oDm}{\bar\Delta_{{\scriptscriptstyle m}}}
\newcommand{\oDM}{\bar\Delta_{{\scriptscriptstyle M}}}

\newcommand{\xiH}{\xi_{{\scriptscriptstyle H}}}
\newcommand{\bxiH}{\bar\xi_{{\scriptscriptstyle H}}}

\newcommand{\gammaM}{\gamma^{{\scriptscriptstyle M}}}
\newcommand{\znd}{z_{{\scriptscriptstyle dp}}}
\newcommand{\zM}{z_{{\scriptscriptstyle M}}}

\newcommand{\be}{\begin{equation}}
\newcommand{\ee}{\end{equation}}
\newcommand{\bea}{\begin{eqnarray}}
\newcommand{\eea}{\end{eqnarray}}
\newcommand{\ba}{\begin{array}}
\newcommand{\ea}{\end{array}}

\begin{document}

\title{On plasma densities maximizing laser wake field acceleration}

\author{Gaetano Fiore$^{1,2}$\footnote{Corresponding author. Email: gaetano.fiore@na.infn.it}, \ Monica De Angelis$^{1}$  \\    
$^{1}$ Dip. di Matematica e Applicazioni, Universit\`a di Napoli ``Federico II'', \\
Complesso Universitario  M. S. Angelo, Via Cintia, 80126 Napoli, Italy\\         
$^{2}$         INFN, Sez. di Napoli, Complesso  MSA,  Via Cintia, 80126 Napoli, Italy
}

\date{}

\maketitle

\begin{abstract}
We summarize the multi-step analytical procedure of Ref. \cite{FioTom26} for tailoring  the initial density of a cold diluted plasma to the laser pulse profile so as to maximize the early stage acceleration of small bunches of electrons self-injected by the first wave-breaking at the density down-ramp.
\end{abstract}




\section{Introduction}\label{sec1}

In view of the paramount applications of particle accelerators (in particle physics, materials science, biology, medicine, industry,  ...), 
today huge investments and research collaborations\footnote{See e.g. the EU-funded project {\it EuPRAXIA} \cite{Eupraxia19AIP,Eupraxia19JPCS,Eupraxia20EPJ}, \url{www.eupraxia-project.eu}, \url{www.eupraxia-facility.org}.}  are devoted to design compact accelerators that use plasma-based  mechanisms of extreme acceleration. 
Laser wake-field acceleration (LWFA)  
\cite{Tajima-Dawson1979,
EsaSchLee09,TajNakMou17}
 is the first and prototypical one: electrons injected in a plasma wave (PW) driven by a very short laser pulse propagating in a diluted  plasma are accelerated ``surfing" the PW. 
The dynamics is ruled by Maxwell equations (eqs) coupled to those of a  kinetic  theory
for plasma  electrons, ions.
A {\it direct problem} (DP) is: solve these eqs equipped with some  initial electromagnetic (EM) field,  densities and velocities of the plasma components
- the ``input" data; solving it determines the corresponding  evolution of the EM field and motion of the plasma - the ``output". Today this can be done approximately via various (semi-)analytic models, rather accurately via particle-in-cell (PIC) codes. Ideally, 
one would like to solve also an {\it inverse problem} (IP): given the desired output (high quality accelerated electron bunches), find an input able to generate it. In general this is an unsolved and  formidable task. 
Approaching such an input by a trial-and-error process is unaffordable by PIC simulations  only, as the latter involve huge costs for each choice of the input; therefore usually one  first looks for promising 
inputs by physical  intuition or simpler (semi-)analytic models, then checks and fine-tunes them by PIC simulations. Even better would be to solve the IP, at least approximately and in simplified situations, before checking and fine-tuning the inputs by PIC simulations,
and doing experiments. This has been done sketchily  in \cite{FioAAC22} and in detail in \cite{FioTom26}. Here we briefly  report on the results of  \cite{FioTom26}.

 We consider a class of inputs (a cold diluted plasma  initially at rest with a suitable upramp-downramp-plateau density profile $\widetilde{n_0}$, hit by an ultra-short and intense laser pulse) first with plane symmetry, 
then with cylindrical symmetry. 
With such plane-symmetric inputs, the motion of the plasma keeps locally hydrodynamic throughout its interaction with the laser pulse. This allows to control (section \ref{Setup}) the propagation and  
wave-breaking (WB) of the excited PW at density inhomogeneities  \cite{Daw59} after the pulse is passed. Assigned the pulse, by our procedure one can then determine in 4 steps   (section \ref{optimizeLWFA}; see fig. \ref{4Steps}) 
$\widetilde{n_0}$s leading to early  self-injection of electrons at the density downramp\footnote{Self-injection at density downramps were studied: e.g. in Ref. \cite{BulEtAl98,
BraEtAl08} for plane symmetric conditions, i.e. 1D models; e.g. in Ref.  \cite{RosBreKat91,MorAnt96,
Tomas03,BraEtAl08} 
 for 3D-models with cylindrical symmetry, in particular in the {\it bubble regime}.}
such that the acceleration  of the first trapped electrons 
is maximized in the first stages of their journey. 
In section \ref{Applic} we  illustrate the procedure by its application to a specific laser pulse and then compare it with the results obtained by Fourier-Bessel Particle-In-Cell (FB-PIC) simulations  from the same inputs, finding a very good  agreement. Finally,  in section \ref{conclusions} we discuss and summarize our results.

We deal with  plane-symmetric inputs adopting a  mainly Lagrangian (as opposed to Eulerian),  fully relativistic plane model (see  section \ref{Setup};  \cite{Fio18JPA,FioDeNAkhFedJov23} and references therein for a review) where 
the input data depend only on time $t$ and the laser pulse direction coordinate $z$, and $\xi=ct\!-\!z$ replaces  $t$ as the independent variable. Correspondingly, all the  electrons having the same initial longitudinal coordinate $Z$ for $t\le\! 0$ (the {\it $Z$ electrons})  comove and keep the same $z$ also for $t>0$ (sections \ref{planemodel}-\ref{specialcase}).  The  motion is  first  hydrodynamic  \cite{Fio18JPA}, then {\it multi-stream} \cite{Daw59} (i.e. different $Z$ electron sheets cannot cross each other in the former, but may in the latter). 
For the former, the Lorentz-Maxwell and electrons' fluid continuity eqs are reduced to the $Z$-family of {\it decoupled pairs} of Hamilton eqs 
 (\ref{heq1}) with $\xi$ playing the role of `time'; each pair rules the longitudinal motion of the sheet of $Z$ electrons and becomes autonomous after the pulse has overcome the latter. The  PW emerges as a collective effect of all sheets. The latter do not intersect as long as the Jacobian $\hat J$ of the map from Lagrangian to Eulerian coordinates keeps positive.  One localizes WBs in spacetime solving the eq. $\hat J= 0$, helped by eq. (\ref{pseudoper}) after the laser-plasma interaction. 
The joint plane-cylindrically symmetric model is valid  as long as we can: i) regard ions as  immobile, ii) neglect 2-particle collisions, iii) neglect effects of the pulse envelope evolution, subluminal propagation and transverse dynamics 
on the electrons; it also determines the spacetime regions where these simplifications are justified  (sections \ref{planemodel}, \ref{3Deffects}, \ref{conclusions}). 

\section{Setup and plane electrodynamic model}
\label{Setup}

Notation: the decomposition of position vector  $\bx$ in the Cartesian coordinates of the laboratory frame reads
 $\bx\!=\!x\bi\!+\!y\bj\!+\!z\bk\!=\bxp\!+\!z\bk$;  for all vector ${\bf V}$ we denote by ${\bf V}^\perp$ its component in the $xy$ plane. Everywhere we use  Gauss CGS units.

\subsection{Rephrasing electrodynamics for a single charged particle}
\label{1-particle}

\begin{figure}
\includegraphics[width=7.3cm]{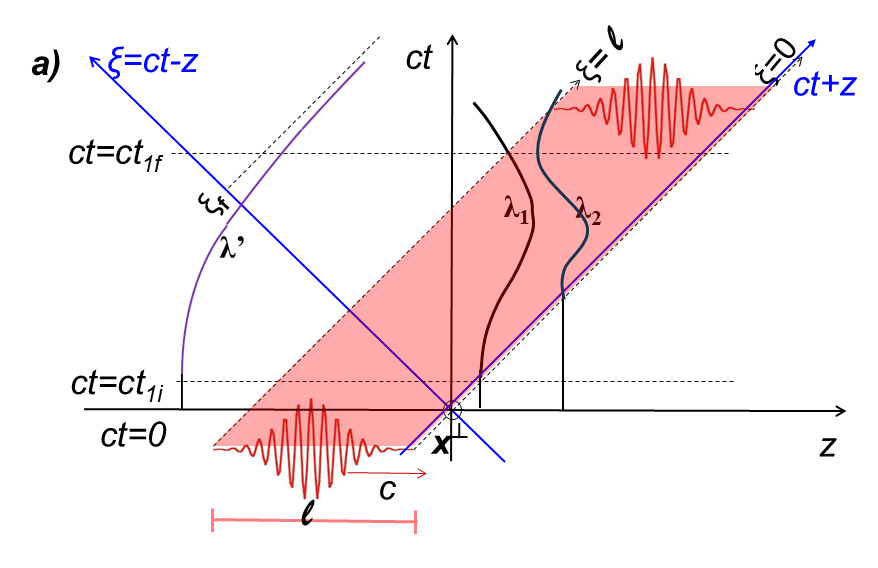}\hfill
\includegraphics[width=7.3cm]{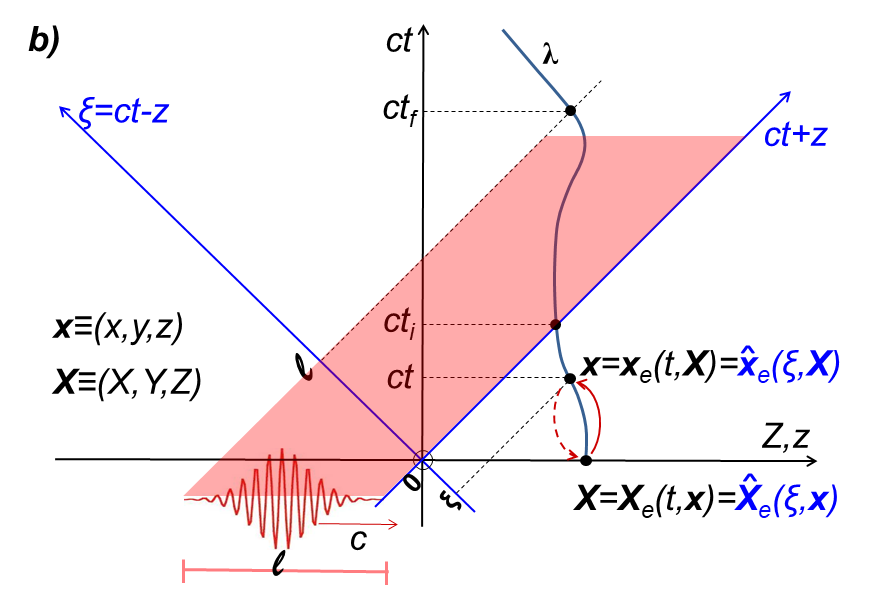}
\caption{$\xi$ vs. $t$ as a  parameter along the worldlines (WLs) of:    a) few particles; b) a ``particle" (i.e. element) of a continuum, labelled by its initial positions $\bX$. \ From a) note that: i) if $ \dot z\stackrel{t\to\infty}{\longrightarrow} c$, the WL has an asymptote $\xi=\xi_f<\infty$, and along this WL $\xi\to\xi_f$ amounts to
$t\to\infty$, see e.g. WL $\lambda'$; ii)
while the instants of intersection with the front and the end of a plane EM wave (\ref{EBfields0}) (whose support are painted pink) depend on the particular WL
(we have pinpointed the ones $t_{1i},t_{1f}$ for $\lambda_1$), the corresponding light-like coordinates are the same for all WLs: $\xi_{1i}=\xi_{2i}=0$, $\xi_{1f}=\xi_{2f}=l$: the pulse acts as a ``clock" for ``time" $\xi$. \ In b) the hydrodynamic regime (HR) holds as long as different WLs  do not intersect, i.e. the maps \ 
$\bX\mapsto \bx$ \ are one-to-one.
We denote Eulerian, Lagrangian  observables as follows:
{\color{red}{Eulerian observables}} \ ${\color{red}{f}}(t,\bx)={\color{red}{\check f}}({\color{blue}{\xi}},\bx)={\color{magenta}{\tilde f}}(t,\bX)={\color{magenta}{\hat f}}({\color{blue}{\xi}},\bX)$ \ {\color{magenta}{Lagrangian  observables}}.}
\label{fig2}
\end{figure}

The (Lorentz)  equations of motion of a charged relativistic particle 
\bea
\displaystyle\dot\Bp =q\bE(t,\bx) + \frac{\Bp  }{\sqrt{m^2c^2\!+\!\Bp^2 }}  \times  q\bB(t,\bx) ,\qquad 
\frac{\dot \bx }c =\frac{\Bp  }{\sqrt{m^2c^2\!+\!\Bp^2 }} 
\label{EOM}
\eea
in an electromagnetic  (EM) field $\bE,\bB$ are non-autonomous and highly nonlinear in the unknowns \  $\bx(t)$, \ $\Bp(t)=mc\,\bu(t)$. Here $c$ is the speed of light, \ $m,q,\bx,\Bp$ \ are the  rest mass, electric charge, position and   relativistic momentum of the particle. 
We also use the associated dimensionless variables: \
$\bb\!\equiv\!\bv/c\!\equiv\!\dot \bx/c$, \  the Lorentz relativistic factor  
$\gamma\!\equiv\!dt/d\tau\!=\!1/\sqrt{1\!-\! \bb^2}$ ($\tau$ is the proper time), the 4-velocity \ $u\!=\!(u^0\!,\bu)
\!\equiv\!(\gamma,\!\gamma \bb)\!=\!\left(\!\frac {p^0}{mc^2},\!\frac {{\Bp}}{mc}\!\right)$, i.e. the dimensionless version of the 4-momentum (whence
$\gamma=\sqrt{1\!+\! \bu^2}$);   
\be
s\equiv\gamma\!- u^z=u^-=\gamma(1-\beta^z)=\tfrac{\gamma}c \tfrac{d\tilde \xi}{dt}>0,       \label{defs0}
\ee
i.e. the light-like component of $u$. \
$\gamma,\bu,\bb$  are the rational function of $\bu^{{\scriptscriptstyle\perp}}\!\!,s$ 
\be
\gamma\!=\!\frac {1\!+\!\bu^{{\scriptscriptstyle\perp}}{}^2\!\!+\!s^2}{2s}, 
\qquad  u^z\!=\!\frac {1\!+\!\bu^{{\scriptscriptstyle\perp}}{}^2\!\!-\!s^2}{2s}, 
 \qquad  \bb\!=\! \frac{\bu}{\gamma};                                   \label{u_es_e}
\ee
$s\!\to\!0$ implies $\gamma,u^z\!\to\!\infty$,
$\dot z\to c$. 
We will denote  as $\big(\bx(t,\bX),\Bp(t,\bX)\big)$
 the  solution of  (\ref{EOM}) 
endowed with initial conditions of the form
\ $\Bp(0)\!=\!\0$, \  $\bx(0)\!=\!\bX \!\equiv\! (X, Y, Z)$, \
we will denote the corresponding solution as $\big(\bx(t,\bX),\Bp(t,\bX)\big)$.
If $\bE,\bB$ depend only on $t,z$, we restrict the gauge requiring the  4-vector potential $A\equiv 
(A^0,\bA)$ to do, as well; then
 eq. (\ref{EOM}a)$^\perp$ becomes \ $\dot{\Bp}^{{\scriptscriptstyle\perp}}=-\frac qc \frac{d\bAp}{dt}$. As $\bAp(t,z)$  we  take the physical observable
\be
\bAp(t,z) \equiv - c\!\! \int^{t}_{ -\infty }\!\!\!  dt' \: \bEp\!(t',z).
\label{Ap}
\ee
$\bEp\!(t,\!\bX)=\0$  for $t\le 0$ implies $\bAp\!(t,\!\bX)=\0$  for $t\le 0$; $\dot{\Bp}^{{\scriptscriptstyle\perp}}=-\frac qc \frac{d\bAp}{dt}$ with  $\Bp(0)\!=\!\0$ is solved by
\be
\bu^{\scriptscriptstyle \perp}=
-q \bAp/mc^2\,. \label{bupgen}
\ee
We model the initial laser pulse 
as the transverse parts 
of an EM field of the form
\be
\bE(t ,\bx)=\Bep(ct\!-\!z)+\bk E^z(t,z),\qquad \bB(t ,\bx)=\bk\times\Bep(ct\!-\!z),\qquad 
t\le 0
\label{EBfields0}
\ee
with $\Bep(\xi)$ supported for simplicity in a finite interval $[0,l]$. Correspondingly, for $t\le 0$ \
$\bAp(t,z)\equiv\Bap(ct\!-\!z)$, where $\Bap(\xi)\equiv -\!\int^{\xi}_{ -\infty }\!\!\!d\zeta\:\Bep(\zeta)$. \
Since $|\dot\bx|\!<\!c$ [by (\ref{EOM}b)], \ $\tilde \xi(t)\!\equiv\!ct\!-\!z(t)$  
admits the inverse $\hat t(\xi)$;  the change  $t\mapsto \xi\!=\!ct\!-\!z$ of independent parameter  along the particle worldline (WL), see fig. \ref{fig2}-a, simplifies (\ref{EOM}a), as it transforms   $\Bep[ct\!-\!z(t)]$, where the {\it unknown} $z(t)$ is in the argument of the highly nonlinear and   rapidly varying function $\Bep(\xi)$, into the {\it known} forcing term $\Bep(\xi)$. 
Let  $\hat \bx(\xi)=\bx(t)$ be the position of the particle 
as a function of $\xi$,   and $c\,\hat t(\xi)\!\equiv\!\xi\!+\!  \hat z(\xi)$. In general, for any particle observable $f(t)$  we  denote $\hat f(\xi)\equiv f\big[\hat t(\xi)]$ and abbreviate 
$\hat f'\!\equiv\! d\hat f/d\xi$.
Eq.  (\ref{EOM}b) becomes \ $\hat\bx'=\hat\bu/\hat s$, while \ $\dot{\Bp}^{{\scriptscriptstyle\perp}}=-\frac qc \frac{d\bAp}{dt}$   becomes  $\hat\bu^{\scriptscriptstyle \perp}{}' (\xi)=\Bep(\xi)\frac {-q}{mc^2}$.
If $Z\ge 0$ the solution (\ref{bupgen}) becomes
$\hat\bu^{\scriptscriptstyle \perp} (\xi)=\frac {-q}{mc^2}\Bap(\xi)$, which replaced into  the longitudinal component of (\ref{EOM}) yields
\be
\hat z' =\frac {1\!+\!v}{2\hat s^2}\!-\!\frac 12, \qquad 
\hat s'(\xi)  = \frac {-q}{mc^2}\check E^z(\xi,\hat z),         \label{reduced}
\ee
$v\equiv \hat\bu^{\scriptscriptstyle \perp}{}^2$. Once 
(\ref{reduced}) 
is solved, we determine  
the whole $\hat\bx(\xi)$ 
integrating  $\hat\bx'\!=\!\hat\bu/\hat s$ over $\xi$:
\bea
&\hat\bx(\xi,\bX)=\bX+\hat \BD\!(\xi), \qquad &\mbox{where}\quad \hat \BD\!(\xi)\!\equiv\!\!\displaystyle\int^\xi_{0}\!\!\! d\eta \,\frac{\hat\bu(\eta)}{\hat s(\eta)}.          \label{hatsol}
\eea
If $\hat s(\xi)$ vanishes  as $\xi\uparrow \xi_f<\infty$, 
then the {\it physical} solution as a function of $\xi,t$  is resp. defined  for $\xi<\xi_f$, 
 for {\it all} $t<\infty$, since by (\ref{reduced}a) \
$\hat t(\xi_f)
=\infty$, \ cf. fig. \ref{fig2}-a. 

Summarizing, (\ref{EOM}) is reduced to (\ref{reduced}).
These  are also Hamilton eqs. in 1D with Hamiltonian  (in $mc^2$ units) $\hat H(z,s,\xi)=\gamma+ \check A^0(\xi, z)q/mc^2$, $\gamma$ depending on $s,\xi$ via (\ref{u_es_e}a),  (\ref{bupgen});  $\hat z,-\hat s,\xi$  resp. play the role of $q,p,t$.
  If $E^z\equiv 0$,  $\Bp(0)=0$,  (\ref{reduced}b) is  solved by $s=1$.

\smallskip
If the pulse is a slowly modulated monochromatic wave (SMMW), e.g.
\ $\Bep\!(\xi)= \bi \:\epsilon(\xi)\,
\sin k\xi$, \
where $k=2\pi/\lambda$ is its  wave number, and $|\epsilon'|\!\ll\! |k\epsilon|$ in the support $[0,l]$ of  the modulating amplitude $\epsilon(\xi)\ge 0$, 
 one  can show (\cite{Fio18JPA}, appendix A.4)  that \
$\Bap(\xi)\!\simeq\! \bi\, \tfrac{\epsilon(\xi)}{k}\,\sin(k\xi\!+\!\tfrac{\pi}{2}) 
$, whence in particular $\Bap\!(\xi),\bup\!(\xi),v(\xi) \!\simeq\!   0$ if $\xi\!>\!l$. Then 
$\hat s$ is practically insensitive   to the rapid oscillations of $\Bep$ (see Remark 2.1 in \cite{FioTom26}), cf.  fig. \ref{graphsb}.b.  

\subsection{Rephrasing electrodynamics for a plasma initially at rest}
\label{planemodel}

We apply the same changes of independent and dependent variables to plasma electrons, appending subscript $e$ (while we regard ions as immobile): 
we denote as $\bx_e(t,\bX)$  the position at time $t$
of the electrons' fluid element contained in the volume element $d^3\!X$ initially located at 
$\bX$, as $\hat \bx_e(\xi,\!\bX)$ the same position    as a function of $\xi$, see fig. \ref{fig2}.b.
 For brevity   we refer to the electrons initially contained: in $d^3\!X$, as the  `$\bX$ electrons';  in a 
region $\Omega$, as the `$\Omega$ electrons'; in the infinitesimal layer (or {\it sheet}) between $Z,Z\!+\!dZ$,
as  the `$Z$ electrons'. In the HR
the maps \ $\bx_e(t, \cdot):\bX\mapsto \bx$, \   $\hat\bx_e(\xi, \cdot):\bX\mapsto \bx$ \ are one-to-one resp.  for all $t,\xi$.
The inverses 
$\bX_e(t,  \cdot), \,\hat \bX_e(\xi,  \cdot)$  fulfill 
\ $\bX_e(t,  \bx)=\hat \bX_e(ct\!-\!z,  \bx)$. \
For the Eulerian electron fluid   density $n_e$, velocity $\bv_e$ we assume  initial conditions
\be 
\bv_e(0 ,\!\bx)\!=\!\0, \qquad n_e(0,\!\bx)\!=\!\widetilde{n_0}(z), 
 \label{asyc}
\ee
where the initial electron (as well as proton) density $\widetilde{n_0}(z)$ consists of an upramp, a downramp, a plateau. 
Up to section \ref{Applic} we model the EM fields $\bE,\bB$ before the impact ($t\le 0$) 
as (\ref{EBfields0}) with $E^z=0$; \ $\widetilde{n_0}(z),\Be^{{\scriptscriptstyle\perp}}(\xi)$ make up the {\it input} of our problem. We shall assume that the pulse  is a  SMMW {\it essentially short (ES) w.r.t. $\widetilde{n_0}$} \cite{FioDeAFedGueJov22}, in the sense
\be
\hs(\xi,Z)\ge \1,  \qquad \mbox{for all \ \ $\xi\!\in\![0,\!l]$, \ \ $Z\!\ge\! 0$.}
 \label{Lncond'}
\ee
Physically this ensures that the pulse overcomes each plasma electron before the $z$-displacement $\Delta$ of the latter  reaches a negative minimum for the first time, as e.g. it occurs  in fig. \ref{fig2}.a for WL $\lambda_1$, but not $\lambda_2$.
ES pulses  guarantee  \cite{FioDeAFedGueJov22,FioDeNAkhFedJov23} that  $\hat J>0$ for all $Z\ge 0$ and $0\le\xi\le l$, so that no 
WB during the laser-plasma interaction (WBDLPI) takes place. \
Sufficient conditions 
for ES 
pulses are given in \cite{FioDeAFedGueJov22,FioDeNAkhFedJov23}; for  non-ultrarelativistic pulses  (\ref{Lncond'}) approximately reduces to $l\lesssim  \sqrt{\!\pi mc^2/n_B e^2}$ \cite{SprEsaTin90PRL,FioFedDeA14}. 
With stronger conditions (SC) on the input one can maket $\big|\hat J-1\big|\ll 1$ for $0\le\xi\le \xi_1^0$.

Since the problem is independent of $x,y$, also the EM field, densities and
velocities obtained solving the Maxwell+plasma equations will depend only on $t,z$; 
similarly, the displacements  \ $\BD_e\equiv \bx_e(t,\!\bX\!) -\!\bX$ will 
actually depend only on $t,Z$ [and their ``hatted" counterparts 
$\hat\BD_e\equiv \hat\bx_e(\xi,\bX)\!-\!\bX$ only on $\xi,Z$].
Eq. (\ref{bupgen}) becomes
 \ $\bup_e=\frac e{mc^2} \bAp$ \ (where again $\bAp(t,z)=\Bap(ct\!-\!z)$  for $t\le 0$).
This relation allows to trade $\bup_e$  for $\bAp$ as an unknown. 
Provided the plasma keeps  collisionless, this plane, fully relativistic Lagrangian approach applies even after the first  WB, 
but with maps $Z\mapsto z_e(t,Z)$, $Z\mapsto \hat z_e(\xi,Z)$  no longer  one-to-one: different electron sheets can go through each other.
The number  of  electrons  per unit transverse surface with longitudinal coordinate $z'\!\le\! z$ at time $t$ is 
\be
 N_e(t,z):=\int^{\infty}_0\!\!\! d Z\:\widetilde{n_{0}}(Z)\:\theta\big[z-z_e(t,Z)\big],
\label{DefN_e}
\ee
where $\theta$ is Heaviside step function (note that $N_e(t,z)=0$ for fixed $t$ and sufficiently small $z$, as $|\dot z_e| < c$, $z_e(0,Z)=Z>0$). Clearly $\partial_z N_e=n_e$. 
In the HR  (\ref{DefN_e}) reduces to  $N_e(t,z)\!=\!\widetilde{N}[ Z_e(t,z)]$  \cite{Fio14JPA,Fio18JPA}), where \ $\widetilde{N}(z):=\int^{z}_0\!\! d z'\,\widetilde{n_0}(z')$ \  
is the number  of  electrons per unit surface in the layer $0\!\le\!z'\!\le\! z$ for $t\le 0$. The solution of Maxwell eqs
\bea
\nabla\cdot\bE=\partial_z E^z=4\pi j^0 
,\qquad \qquad \partial_0E^z+4\pi j^z /c=(\nabla\times\bB)^z=0
\label{Maxwell'}
\eea
($j^0(t,z)=e[\widetilde{n_0}(z)-n_e(t,z)]$, $\bjc=-en_e \bv_e$ are the electric charge density and current density)  fulfilling 
(\ref{asyc}) is related to $N_e (t, z)$ by the left equation in
\be
E^z(t, z)\!=\!4\pi e \big[
\widetilde{N}(z)\!-\! N_e (t, z)\big]
\qquad \Leftrightarrow\qquad \check E^z(\xi, z)\!=\!4\pi e  \big[
\widetilde{N}(z)\!-\! \check N_e (\xi, z)\big]; \label{elFL}
\ee
the right equation yields the Eulerian longitudinal electric field as a function of $\xi, z$ \cite{Fio18JPA}. Eq. (\ref{elFL}) regularizes Maxwell eqs (\ref{Maxwell'}),
because $N_e(t,z)$ keeps finite, and (\ref{elFL}) make sense, {\it everywhere}, even at  spacetime points $(t,z)$ where the HR is broken and WB occurs, i.e. where  $J\equiv\partial z_e/\partial Z=0$, 
what makes  $n_{e}(t,z)$ divergent and (\ref{Maxwell'}) ill-defined.

Via (\ref{DefN_e}), (\ref{elFL})  and $n_e=\partial_z N_e$ we can express $n_e,E^z$  in terms of  the assigned $\widetilde{n_0}$
and of the still unknown  $ z_e(t,Z)$  (or equivalently, $\hat z_e(\xi,Z)$), i.e. of the longitudinal motion, also after WB; 
thereby  they further reduce the number of unknowns. The remaining ones are $\bA\!^{{\scriptscriptstyle\perp}},\bx_e$ and $s_e$. 
$\bAp$ is coupled to the current via the Maxwell eq. \ $\Box\bAp=4\pi\bjp$ (in the Landau gauges), where \ $-\bjp\!=e n_e\bb^{\scriptscriptstyle \perp}_e=e n_e\bup_e/ \gamma_e= e^2 n_e\bAp/ mc^2\gamma_e\equiv \bAp f/\pi$, \  by (\ref{bupgen}). 
Under our assumptions about the supports of $\Bep,\widetilde{n_0}$, we have $\bj\!=\!\0$ if  $ct\!\le\! |z|$, by causality.
Changing independent variables $(ct,z)\mapsto(\xi,\xip\equiv ct\!+\!z)$, noting that $\Box=4\frac{\partial}{\partial \xi}\frac{\partial}{\partial \xip}$  and setting
$\check g(\xi,\xip)=g(t,z)$ (for all functions $g$), we obtain $\check\bj\!=\!\0$ if either $\xi\!\le\! 0$ or $\xip\!\le\! 0$ and transform the previous eq. into
\ $\frac{\partial}{\partial \xi}\frac{\partial}{\partial \xip}\check\bAp(\xi,\xip)=-[\check\bAp  \check f](\xi,\xip)$, \ 
which must be equipped with the 
condition \ $\bAp(t,z)=\Bap(ct\!-\!z)$  \ for $t\le 0$. 
Abbreviating \
  $v\!\equiv\!\hat\bu^{\scriptscriptstyle \perp}_e{}^2$, 
$\hat\Delta\!\equiv\!\hat\Delta_e^z\!=\!\hze\!-\!Z$,  $\hat s\!\equiv\!\hat s_e$, 
$K\equiv\frac{4\pi e^2}{mc^2}$, \
 (\ref{reduced}) 
take the form  \cite{FioDeN16}
\bea
\hat\Delta'(\xi,Z)=\displaystyle\frac {1\!+\!v}{2\hat s^2}\!-\!\frac 12, \qquad 
\hat s'(\xi,Z)
=K\left\{\!
\widetilde{N}\left[Z\!+\!\hat\Delta\right] \!-\! \widetilde{N}(Z)\!\right\} 
\label{heq1} 
\eea
in the HR. 
More generally, $\check E^z$ is given by (\ref{elFL}b), and (\ref{heq1}b) is to be replaced by
\be
\hat s'(\xi,Z) 
= K  \left\{ 
\widetilde{N}\big[
\hat z_e(\xi,Z) \big]-\!\int^\infty_0\!\!\!\!\! d\zeta\,\widetilde{n_0}(\zeta)\, \theta\big[\hat z_e(\xi,\!Z)\!-\!\hat z_e(\xi,\!\zeta)\big] \right\};  \label{Newheq1b}
\ee
the first, second  term at the right-hand side (rhs) are due to the interaction of the $Z$ electrons resp. with ions,  other electrons.
Eqs. (\ref{heq1}-\ref{Newheq1b}) are equipped with the initial conditions (IC)
\ $\hat\Delta(-Z,\!Z)\!=\!0$, $\hat s(-Z,\!Z)\!=\! 1$.  Since 
$\bAp\!=\!\0$ for  $ct\!\le\!z$, then $v,\hat\Delta,\hat s-1$ remain zero until $\xi=0$, 
and we can shift the IC to
\bea
&&  \: \hat \Delta(0,\!Z)\!=\!0,  \qquad\qquad
 \hat s(0,\!Z)\!=\! 1. \qquad\qquad\qquad\qquad  \label{heq2}
\eea
Since  $\bA\!^{{\scriptscriptstyle\perp}}(t,z)=\Bap(ct\!-\!z) $ for $t\le 0$,  this equality and 
the one  \  $\hat\bu^{{\scriptscriptstyle\perp}}_e\!=\! e\Bap/{mc^2}$ \ approximately hold  for small $t>0$.
Replacing $\bA\!^{{\scriptscriptstyle\perp}}(t,z)\mapsto\Bap(ct\!-\!z) $ makes $\hat\bu ^{{\scriptscriptstyle\perp}}_e$ and the forcing term $v$   {\it known} functions of $\xi$ only, and 
 (\ref{heq1})  a family parametrized by $Z$ of {\it decoupled ODEs}:
correspondingly, in the HR   the eqs of motion of different electron
sheets are decoupled. 
Actually, their solutions are accurate  within a rather thick layer $z\lesssim \zM$
 (cf. \cite{FioTom26} section 2.4
). 
Henceforth we shall set $\bA\!^{{\scriptscriptstyle\perp}}(t,z)=\Bap(ct\!-\!z) $ everywhere.

\begin{figure}
\includegraphics[width=8.39cm]{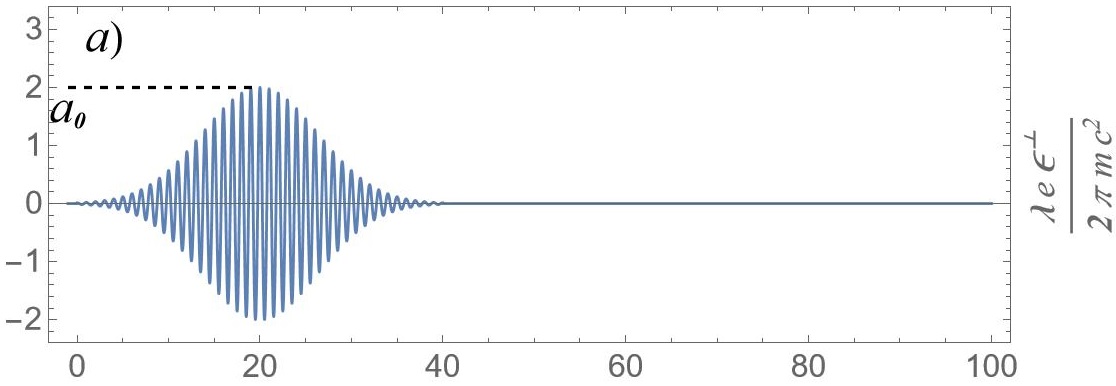} \hfill\includegraphics[width=6.11cm]{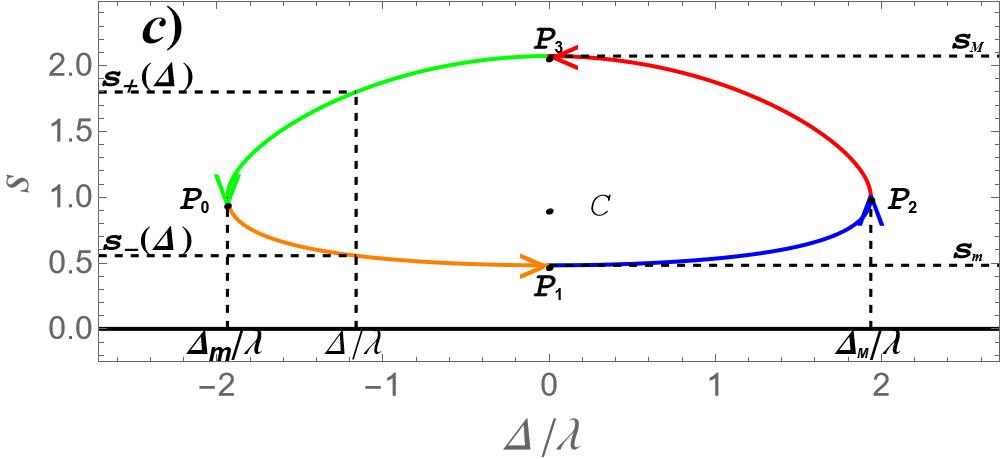}\\
\includegraphics[width=8.49cm]{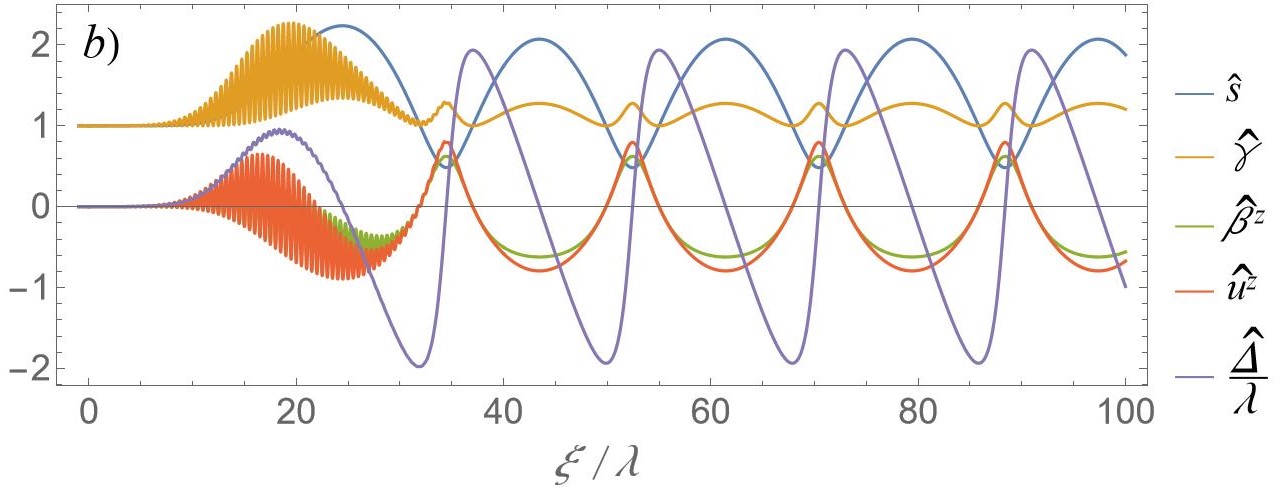}\hfill \includegraphics[width=7.49cm]{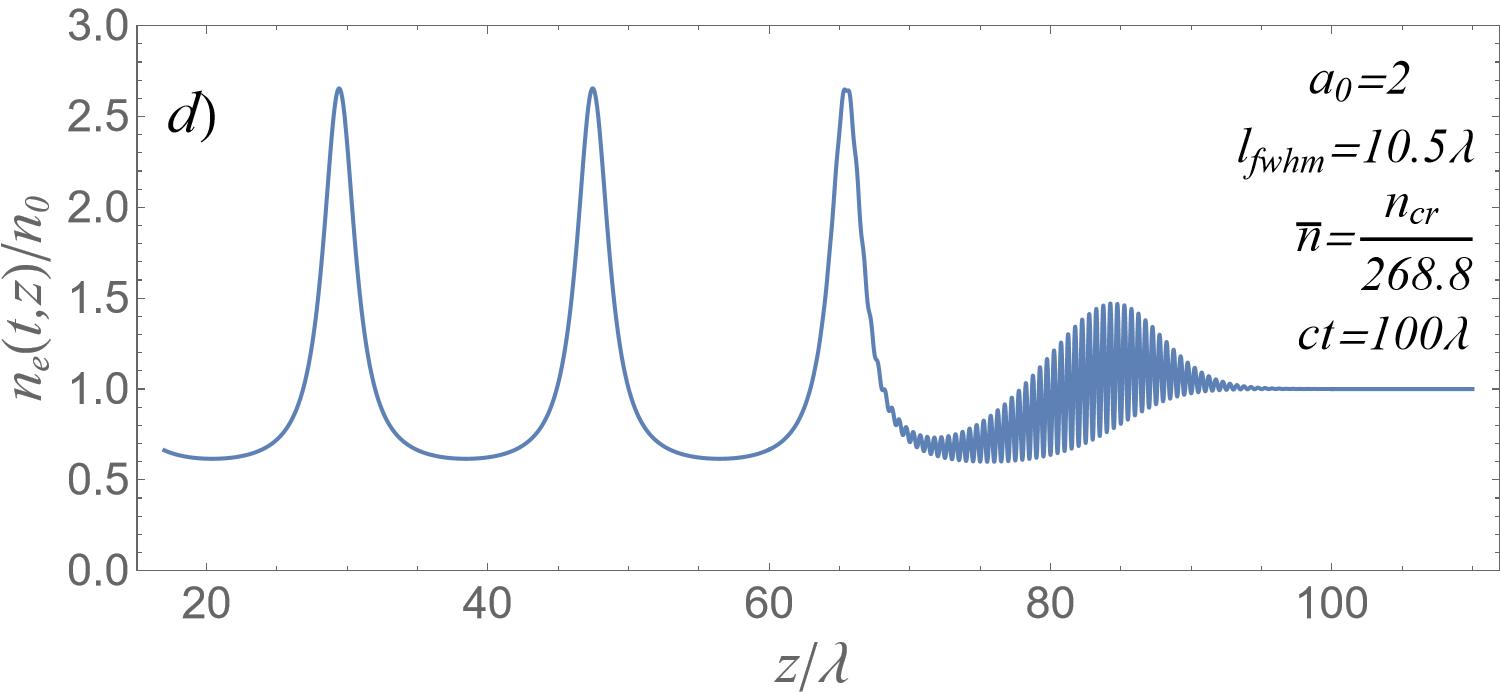}
\caption{
(a)  Normalized Gaussian pulse of FWHM $l'
\!=\!10.5\lambda$, linear polarization, 
peak  amplitude $a_0\!\equiv\!\lambda eE^{\scriptscriptstyle \perp}_{\scriptscriptstyle M}/2\pi mc^2\!=\!2$. We consider $l\!=\!40\lambda$ and cut the tails outside $|\xi\!-\!l/2|\!<\!l/2$. 
\ \ (b) \ Corresponding  solution of (\ref{heq1}-\ref{heq2})  if $\widetilde{n_0}(z)\!=\!\bar{n}^j\!\equiv\! n_{cr}/268.8$ 
($n_{cr}\!=\! \pi mc^2/e^2\lambda^2$ is the critical density); as a result, $E/mc^2\equiv h\!=\!1.28$. Adopting $\bar{n}=\bar{n}^j$ as the density plateau maximizes the LWFA of test electrons, see section \ref{WFA.b}. A wavelength $\lambda=0.8\mu$m  leads to a peak  intensity $I\!=\!1.7\!\times\!10^{19}$W/cm$^2$ and
$\bar{n}^j\!=\!6.5\times\! 10^{18}$cm$^{-3}$. 
\  Corresponding: \ (c) \  phase portrait (at $\xi>l$); \ (d) \ electron density
at $t=100\lambda/c$.}
\label{graphsb}
\end{figure}

Again,   (\ref{heq1}) have the form of  Hamilton eqs   $q'=\partial \hat H/\partial p$, $p'=-\partial \hat H/\partial q$  of a 1-dim system for all $Z$:   $\xi,\hat\Delta, -\hat s$  play the role of $t,q,p$,   the Hamiltonian  is \cite{FioDeN16} 
\bea
\hat H( \hat \Delta, \hat s,\xi;Z)\equiv \gamma(\hat s;\xi)+ \U( \hat \Delta;Z), \qquad\qquad
    \label{hamiltonian} \\[6pt]
\gamma(s;\!\xi) \!\equiv\frac{s^2\!+\!1\!+\!v(\xi)}{2s},\qquad
\frac{\U( \Delta;\!z)}K \!\equiv\! \int^{z \!+\!  \Delta}_z\!\!\!\!\!\!\!\!\! d\zeta\,\widetilde{N}(\zeta)
- \widetilde{N}\!(z)  \Delta;
\nonumber                            
\eea
$H,\gamma\!-\!1$, $\U$ act as total, kinetic, potential energy  in $mc^2$ units.
We  
solve eqs (\ref{heq1}-\ref{heq2}) in the unknown $\hat P\equiv(\hat\Delta,\hat s)$ numerically; or by quadrature for 
$\xi\!\ge\! l$. Finally, for all $Z>0$ eq. $\hat\bx_e{}'\!=\!\hat\bu_e/\hat s$
is solved by (\ref{hatsol}).
In the HR,  $\hat H$ 
is conserved  for $\xi\!\ge\!l$; its
value is 
\bea
h(Z) \equiv 1+\!\int^l_0\!\!d\xi \: v'(\xi)/\hat s(\xi,Z).  \label{defh}
\eea
The  associated path $\Gamma$ in phase space is a cycle with center $C\equiv\big(0,\sqrt{1\!+\!v}|_{\xi= l}\big)$,
like in fig. \ref{graphsb}-c.  
By a SMMW pulse $v(l)\ll 1$ (see e.g. \cite{FioDeNAkhFedJov23}), and we can 
approximate $C\!=\!(0,\1)$, $v(\xi)\!=\!0$,  $\hbup_e(\xi)\!=\!\0$,  and by (\ref{hatsol}) \
$\hat\bx^{\scriptscriptstyle \perp}_e(\xi,\!\bX)\!=$const (purely longitudinal motion)  for $\xi\!\ge\! l$. 
The points $P\equiv (\Delta,s)$ of $\Gamma$ satisfy the
eq $\hat H(\Delta,s;Z)\!=\!h(Z)$, a quadratic equation in $s$, whose solutions we denote as
$\spm(\Delta,Z)$; the points
\be
P_0\!\equiv\!(\Dm,\!\1), \quad
 P_1\!\equiv\!(0,\!\smm), \quad
P_2\!\equiv\!(\DM,\!\1), \quad
 P_3\!\equiv\!(0,\!\sM)  \label{Points_i}
\ee
minimize/maximize $\Delta$ or $s$, see e.g. fig. \ref{graphsb}.c. $\DM\!>\!0,\Dm\!<\!0$ solve the equation $\U(\Delta;Z)\!=\!h(Z)\!-\!\1$, while  
 $\sM(Z)=\sp(0,\!Z)
$, $\smm(Z)=\sm(0,\!Z)
$. \
$\hat P(\xi,Z)$ moves anticlockwise passing in the order through
$P_0,P_1,P_2,P_3$ at each turn; we  denote   as $\xi^i_k$ ($i=0,1,2,3$) the value  of $\xi\ge l$ such that  $P(\xi^i_k,Z)=P_i(Z)$ during the $k$-th turn, $k\in\NN_0$, and as $\uxi^{i+1}$ the $\xi$-lapse spent to go from $P_i$ to $P_{i+1}$. Clearly
\bea
\xi_k^0=\xi_0^0\!+\!k\xiH,\qquad\xi_k^1=\xi_k^0\!+\!\uxi^1,\qquad\xi_k^2=\xi_k^1\!+\!\uxi^2,
\qquad\xi_k^3=\xi_k^2\!+\!\uxi^3,   \label{Def_xi^0_k}
\eea
and $\uxi^1\!+\!\uxi^2\!+\!\uxi^3\!+\!\uxi^4=:\xiH$ is the period of the periodic motion. \
By quadrature,
\be
\xiH(Z)=2\int^{\DM(Z)}_{\Dm(Z)}\!\!\!\!\!\!\!\!\!d\Delta\, \frac{\breve{\gamma}(\Delta;Z)}{\sqrt{ \breve{\gamma}^2(\Delta;Z)-\1}}, \quad  \breve{\gamma}\equiv h\!-\!\U.                        \label{period}
\ee 
$\uxi^{i+1}-\frac14 \xiH$ for $i=0,1,2,3$ equal
$\Dm,-\DM,\DM,-\Dm$ respectively.
The  map  $\hat \bx_e(\xi,\cdot)\!:\!\bX\!\mapsto\!  \bx$ 
is invertible,  and the hydrodynamic description (HD) is justified,  as long as \
$\hat J \equiv  \det\left(\frac{\partial\hat \bx_e}{\partial \bX}\right)   \stackrel{(\ref{hatsol})}{=} \frac{\partial\hat z_e}{\partial Z} > 0$ \
for all $Z$. The PW emerges as a collective effect, 
see e.g. fig.  \ref{Worldlinescrossings-new_densita3}: we  recover the Eulerian $\bu_e,\!\gamma_e,\!\bb_e$   replacing $(\xi,\!Z)\!\mapsto\! \big(ct\!-\!z,Z_e(t,\!z)\big)$ in 
 $\hat\bu_e,\!\hat\gamma_e,\!\hat\bb_e$, e.g. $\bu_e(t,z )=\hat\bu_e\!\left[ct\!-\!z, Z_e(t, z)\right]$. \
The electron density diverges where $\hat J=0$, because \cite{FioDeN16}
\be
n_e(t,z)\!=\!\left[ \frac{\hat\gamma\,\widetilde{n_{0}}}{\hat s \,\hat J}\right]_{(\xi,Z)=\big(ct\!-z,\hat Z_e(ct\!-z,z)\big)}=\left.\frac{\widetilde{n_0}(Z)}
{(1\!-\!\hat\beta^z) \hat J}\right\vert_{(\xi,Z)=\big(ct\!-z,Z_e(t,z)\big)}.
\label{expln_e}
\ee

One can estimate  the  energy depletion of the pulse vs $z$ by arguments of total energy conservation \cite{FioTom26}. For a pulse as in fig. \ref{graphsb} and a stepwise density $\widetilde{n_0}(z)=\bar{n}^j\, \theta(z)$ one finds a relative energy depletion of $1/20$ after $\znd\simeq 1070\lambda>\zM$.

\subsection{Special case: \ plasma with a constant initial density}
\label{specialcase}

If \ $\widetilde{n_0}( Z ) =\bar{n}$ \ then 
(\ref{heq1}-\ref{heq2}) is no longer $Z$-dependent and  reduces to the  Cauchy problem of a forced, relativistic harmonic oscillator with equilibrium at $\Delta\!=\!0$:
\bea
\hat\Delta'=\displaystyle\frac {1\!+\!v}{2\hat s^2}\!-\!\frac 12,\qquad\quad
\hat s'=M\hat\Delta,\qquad \qquad \hat\Delta(0)\!=\!0, \quad \hat s(0)\!=\! 1,
\label{e1}
\eea
 where $ M \!\equiv\!K\bar{n}\!=\!4\pi e^2\bar{n}/mc^2 \!=\!\omega_p^2/c^2
$ ($\omega_p$ is the {\it plasma angular frequency}).  From $\partial\hat\Delta/\partial Z\!\equiv\!0$ it follows $\hat J\!=\!1$, which guarantees the HR for ever. The solution  of (\ref{e1}) (as well as  $h$, $\hat\bu_e,\hat\BD$) depend on $\bar{n}$, but not on $Z$; we denote it by $\bar P(\xi;\bar{n})\equiv \big(\Delta(\xi 
;\bar{n}),s(\xi;\bar{n})\big)$ or more synthetically  $\bar P(\xi)\equiv \big(\Delta(\xi),s(\xi)\big)$. It describes the motion  of every electron sheet. We denote by  $\bar{h},\ospm,\osmm,\osM,\oDM,\oDm,\bar P_i,\bxiH,\ouxi^i,\bar\xi^i_k...$ the associated  $h,\spm,\smm,\sM,\DM,\Dm,P_i,\xiH,\uxi^i,\xi^i_k,...$; they depend on $\bar n$  only. 
Since $\U\!\equiv\!M\Delta^2/2$, also $\oDM\!=\!-\oDm\!=\!\sqrt{2(\bar{h}\!-\!1)/M}$ is
$Z$-independent.
The inverse functions $Z_e(t,\!z)$ and $\hat Z_e(\xi,\!z)$ of $z_e(t,\!Z),\hat z_e(\xi,\!Z)$ have the closed forms  \ $Z_e(t,z)=z-\Delta(ct\!-\!z)$, $\hat Z_e(\xi,z)=z\!-\!\Delta(\xi)$,
which make all Eulerian fields - such as (\ref{expln_e}) - completely explicit and 
dependent on $t,z$ only through $ct\!-\!z$, i.e. propagating as travelling-waves; in particular (\ref{expln_e}) becomes \cite{AkhPol56} \ $ n_e(t,z)
=
\frac{\bar{n}}2 \, \left[1\!+\! \frac{1\!+\!v(ct\!-\!z)}{s^2(ct\!-\!z)}\right]=
\frac{\bar{n}}{1-\beta^z(ct\!-\!z)}$.
The period (\ref{period}) 
$\bar \xi_{{\scriptscriptstyle H}}/c$ reduces to  $t_{{\scriptscriptstyle H}}^{{\scriptscriptstyle nr}}\!\equiv\!\sqrt{\!\pi m/\bar{n} e^2}$, $t_{{\scriptscriptstyle H}}^{{\scriptscriptstyle ur}}\!\simeq\! \tfrac{15}{8}\sqrt{\!\bar{h}\pi m/2\bar{n} e^2}$ 
 resp.  in the nonrelativistic  limit $\bar{h}\!\to\!1$ and the  ultrarelativistic one $\bar{h}\!\to\!\infty$.
 In fig. \ref{graphsb} we plot a Gaussian-modulated $\Bep(\xi)$ and the corresponding solution of (\ref{e1}) 
if $Ml_{fwhm}^2\!\simeq\!11$. 
The  solution manifestly becomes periodic   for $\xi\!\ge\! l$, i.e.  after the pulse has passed. 

\begin{figure}
\includegraphics[height=5cm]{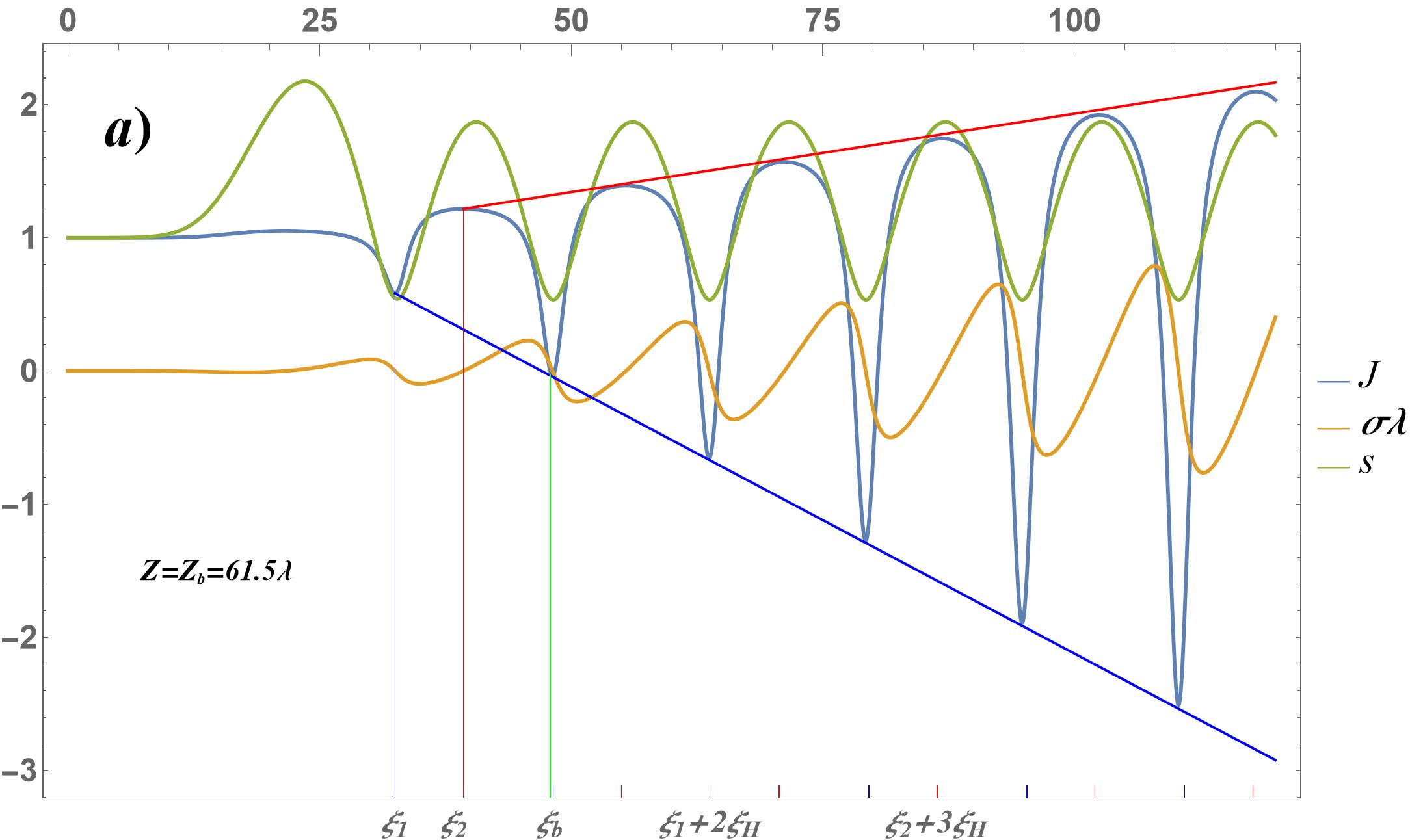}\hfill
\includegraphics[height=5cm]{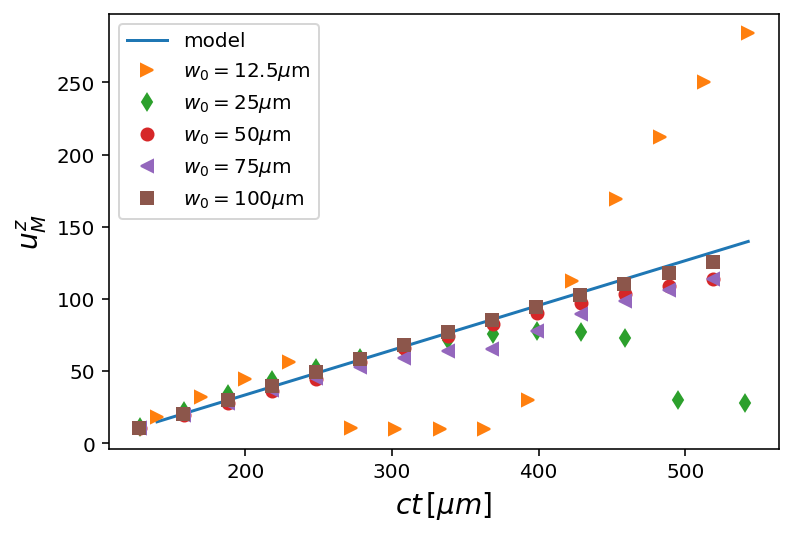}
\caption{
\ (a) \ $\hat J,\hat\sigma\equiv \partial \hat s/\partial Z$  vs. $\xi$ for $Z=Z_{b}\simeq 61.5\lambda$ and input data as in fig.  \ref{Worldlinescrossings-new_densita3}.
\ (b) \ 
Maximal  longitudinal momentum $u^z_{\scriptscriptstyle M}$ vs. $ct\sim z$, obtained by quasi 3D FBPIC simulations with pulse waist  $w_0$ in the range $12.5-100 \mu m$ (i.e. $6 \lesssim k_p w_0\lesssim 50$) and the initial density of fig. \ref{Worldlinescrossings-new_densita3}-a,  
and prediction from the theory (blue line).
The results show that the 1D approximation closely mimics the 3D geometry simulation results for $w_0=100\mu$m and is already acceptable for $w_0=50\mu$m.}
\label{graphs3}       
\end{figure}

\subsection{Localizing wave-breakings}
\label{WB-localization}

The periodicity identity \ $\hat z_e\!\left[\xi+k\,\xiH(Z),\!Z\right]\!=\!\hat z_e(\xi,\!Z)$ \ holds for 
$k\!\in\!\NN$, $\xi\!>\!l$ in the HR; differentiating it w.r.t. $Z$ and setting $\Phi \!\equiv\!
\partial\xiH/\partial Z
$  one  finds \cite{FioDeNAkhFedJov23}
\be
\hat J\!\left(\xi+k\xiH,Z\right)=\hat J(\xi,Z)-k\,\Phi (Z)\,\hat\Delta'\!\left(\xi,Z\right) ,
  \label{pseudoper}
\ee
see  fig. \ref{graphs3}-a. Via (\ref{pseudoper}) we can extend our knowledge of  $ \hat J$ from $[l, l\!+\!\xiH[$ 
to all $\xi\ge l$ preceding the first WB. Since $\hat\Delta'$ changes sign twice in each period, a WB at sufficiently large $\xi$ (and $t$) is unavoidable unless $\widetilde{n_0}\!=$const, as well known \cite{Daw59}. $\Phi(Z)$ is positive, negative if $\widetilde{n_0}(Z)$ decreases, grows at $Z$. 
For all $Z$, let  $\xi_{br}(Z)$ be the smallest $\xi\ge l$ 
such that $\hat J(\xi,Z)=0$, 
and $k(Z)\in\NN_0$ be the integer such that
$\xi_{br}(Z)\in[\xi_k^0(Z),\xi_{k+1}^0(Z)[$; if $\xi_{br}(Z)$ does not exist we set $k(Z)=\infty$.
By causality, outside the  future Cauchy developments of all points $P\!_{br}(Z)\equiv \big(\xi_{br}(Z),\hat z_e[\xi_{br}(Z),Z]\big)$ the HD is still valid;
inside them the dynamics will be ruled by  (\ref{heq1}a-\ref{Newheq1b}) rather (\ref{heq1}).
The `first' (i.e. `earliest' w.r.t. `time' $\xi$) WB takes place at $P\!_{br}(Z_{b})$, where $Z_{b}$ minimizes $\xi_{br}(Z)$; we abbreviate 
$\xi_{b}\equiv\xi_{br}\big(Z_{b}\big)$, $k_{b}\equiv k\big(Z_{b}\big)$.
Assuming a pulse satisfying the SC, we can approximate $\hat J(\xi,Z)=1$ for all   $\xi\in[\xi_0^0(Z),\xi_1^0(Z)]$ and determine $k(Z)$ as the smallest integer such that
(\ref{pseudoper}) vanishes at some $\xi$ in such an interval.
On a density downramp 
one thus finds
\be
k(Z)=\left[K_{br}(Z)\right], \qquad 
K_{br}(Z)\equiv \left( h(Z)/\sqrt{h^2(Z)\!-\!\1}- 1 \right)/\: \Phi(Z);
\label{rate0}
\ee
$[a]$ is the integer part of $a\in\RR^+$. 
 $k(Z)\gg 1$ implies $\xi_{br}(Z)\simeq \xi_k^1(Z)$,
$\hat P\big(\xi_{br},Z\big)\simeq P_1(Z)$.

If the relative variation of $\widetilde{n_0}$ over \ $\I\!\equiv\![Z\!+\!\Dm(Z),Z\!+\!\DM(Z)]$ \ is small, i.e.
\be
\left|1- \widetilde{n_0}(Z')/\widetilde{n_0}(Z)\right|
\ll 1\qquad \mbox{for all $Z'\in\I(Z)$},
\label{SlowDensityVar}
\ee
we can approximate  $\DM(Z)\simeq \big|\Dm(Z)\big|\simeq\oDM[\widetilde{n_0}(Z)\big]\!=\!\sqrt{2\{\bar{h}[\widetilde{n_0}(Z)\big]\!-\!1\}/M}$, $\hat P(\xi,\!Z)\simeq \bar P\big[\xi;\!\widetilde{n_0}(Z)\big]$ (
cf. section \ref{specialcase}), which replaced in the definition of $\I$, make it easier to check first condition  (\ref{SlowDensityVar}) itself, then  the no-WBDLPI conditions of \cite{FioDeAFedGueJov22,FioDeNAkhFedJov23}.

\subsection{WFA of injected electrons in the plane model}
\label{planeWFA}

If a test electron is injected  in the PW at $\xi_0\!>\!l$ with $\hbup_i(\xi_0)=0$,
then   its $\hat z_i,\hat s_i$ are ruled by equations (\ref{reduced}), which become \cite{FioDeNAkhFedJov23} 
\bea
\hat z_i'= \displaystyle\frac {1\!-\!\hat s_i^2}{2\hat s_i^2}, \quad 
\hat s_i'(\xi)=K\!\left\{\!
\widetilde{N}\!\left[\hat z_i(\xi) \right] \!-\! \widetilde{N}\!\left[\hat Z_e\!\left(\xi,\!\hat z_i(\xi) \right) \right] \!\right\}\!.\qquad                 \label{heq-test}
\eea
Since $\widetilde{N}(z)=\widetilde{N}(z_s)\!+\!\bar{n} (z\!-\! z_s)$ for $z\ge z_s$,  (\ref{heq-test}b) along the density plateau  reduces to $\hat s_i'=M\Delta$, 
i.e. eq. (\ref{e1}b) fulfilled by $s(\xi)\equiv s(\xi;\bar{n})$. Hence, if $s_{i0}\!>\!0$,  $z_{i0}\!\ge\! z_q\!\equiv\! z_s\!+\!\oDM$, (\ref{heq-test}) with  initial conditions 
$(\hat z_i,\hat s_i)_{\xi=\xi_0}\!=\!(z_{i0}, s_{i0})$ is solved by
\be
\hat s_i(\xi)
=\delta s+s(\xi),\quad\hat z_i(\xi)=z_{i0}+\!\!\int^\xi_{\xi_0}\!\!  \frac{dy}2\left[\frac {1}{\hat s_i^2(y)}\!-\!1\right],  \label{test-motion}
\ee
as long as $\hat z_i\!\ge\! z_q$. Here  \ $\delta s\equiv s_{i0}\!-\!s(\xi_0)$; \ if it fulfills the
{\bf trapping condition}
\be
s_i^m\equiv \osmm\!+\!\delta s < 0, \label{trap}
\ee
then  $\hat s_i(\xi_f)=0$, $\hat s_i'(\xi_f)=s'(\xi_f)<0$ for some $\xi_f\!>\!\xi_0$;  in the limit $\xi\uparrow \xi_f$ (corresponding to $t\to\infty$) \
 $\hat s_i(\xi)\simeq \! \left|s' (\xi_f)\right|(\xi_f\!-\!\xi)=\! M\left|\Delta (\xi_f)\right|(\xi_f\!-\!\xi)$, \ and 
\be
\hat z_i(\xi)\, \simeq   \,
1\:/\:2\left[ M\Delta(\xi_f)\right]^2 (\xi_f\!-\!\xi)
\: \to 
\: \infty. 
\label{approx}
\ee
In other words, {\bf  the electron  remains trapped in the bucket of the PW localized around $\xi=\xi_f$ while its velocity grows and goes to $c$}.  Equivalently, as $t\to  \infty$ the electron tends to the travelling point $(t,ct\!-\!\xi_f)$
of  the bucket.  On the latter the longitudinal electric field has the constant value $\bar E^z=s'(\xi_f)mc^2/e=4\pi e\bar{n}\Delta(\xi_f)$; these equalities are based on (\ref{reduced}b), (\ref{e1}).
Solving (\ref{approx}) for $\xi_f\!-\!\xi$ we  express $\hat s_i$,  $\hat \gamma_i$ in terms of $ z_i$:
\be
\gamma_i=\frac{1}{2 s_i}+\frac{s_i}2
\:\simeq \: F \: \frac{z_i}{\lambda}\: \stackrel{ z_i\to \infty}{-\!\!\!-\!\!\!-\!\!\!\longrightarrow} \: \infty, \label{s_i^m<0|s_iz_i}
\ee
$F\!\equiv\! M\lambda \left|\Delta(\xi_f)\right|$.
Hence, in this simplified model  trapped test electrons {\it cannot dephase},
as the phase velocity of the PW is $c$, and their {\it energy grows proportionally to the travelled distance}. 
Of course, (\ref{s_i^m<0|s_iz_i}) is reliable 
where the change of the ponderomotive force by the pulse 
is negligible, $0\le z_i\le \zM\lesssim\znd$. \
Fixed  $z_i, \bar{n}$,  maximizing $|\bar E^z|=4\pi e|\Delta(\xi_f)|$ we make the  electron experience the maximal value  $E^z_{\scriptscriptstyle M}$  of the oscillating longitudinal electric field (along the plateau of height $\bar{n}$),
and thus the maximal rate of acceleration 
$F= eE^z_{\scriptscriptstyle M}/mc^2$. This is achieved if
$\xi_f=\bar\xi_k^0$ for some $k\in\NN_0$, so that
 $|\Delta(\xi_f)|$ takes  its maximum value $|\Dm|\!=\!\sqrt{2\big(\bar{h}\!-\!1\big)/M}$ (see section \ref{specialcase}), what leads to
\be
\delta s\equiv s_{i0}\!-\!s(\xi_0)=-\1
\label{PhaseCond}
\ee
as the {\bf phase condition} \cite{FioAAC22} for maximizing $F$, and WFA, at fixed $\bar{n}$. Thereby,
\be
\gamma_i(z_i; \bar{n}) \: \simeq \: \sqrt{ j(\bar{n})}\:\:  
\tfrac{z_i}{\lambda}, \qquad j(\bar{n})\equiv 8\pi^2\tfrac{\bar{n}}{n_{cr}}\big[\bar h(\bar{n})\!-\!1\big].        \label{gamma^M(z_i)}
\ee

\section{Solving an IP: our LWFA optimization procedure}
\label{optimizeLWFA}

\begin{figure}
\includegraphics[width=15.5cm]{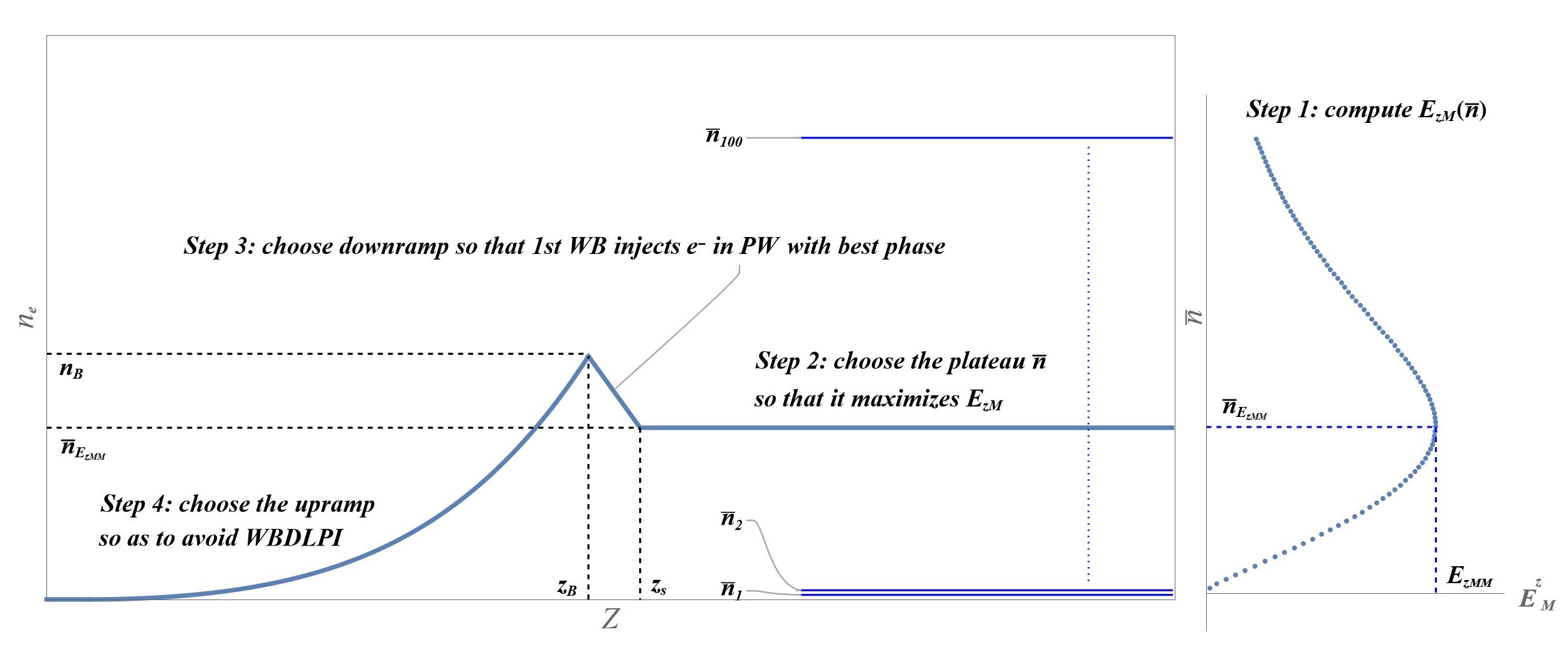} 
\caption{Example of 4-step determination of an optimal plasma density profile.}
\label{4Steps}
\end{figure}
The main 4 steps of our optimization procedure are illustrated in fig. \ref{4Steps}, where an optimal density profile $\widetilde{n_0}$ for the pulse of fig. \ref{graphsb}a, assumed to satisfy (\ref{SlowDensityVar})  and  the SC, is determined and plot. 
Step 1 determines the maximal value  $E^z_{\scriptscriptstyle M}$  (after the pulse has passed) of the PW oscillating longitudinal electric field in the plateau region as a function of the plateau density $\bar{n}$; Step 2 fixes  $\bar{n}$ so as to maximize  $E^z_{\scriptscriptstyle M}$; Step 3 determines linear density downramps giving the first  self-injected electrons (FSIE) into the PW the right phase for the highest possible acceleration; Step 4 determines upramps preventing WBs that may causally interfere with the FSIE; solving again the DP we can check  how effective  the resulting $\widetilde{n_0}$ is and further improve it by fine-tuning  the downramp parameters (Step 5).
With the associated cylindrically symmetric inputs, by causality arguments, the same extreme acceleration is experienced by on-axis FSIE, provided the pulse waist $w_0$ is sufficiently large. 
Steps 3, 4  entail approximations used to make inversion formulae not too complicated. We use the notation of fig.  \ref{4Steps} to feature  the  upramp, downramp, plateau of $\widetilde{n_0}$. The length of the downramp is $\delta Z_{dr}\!\equiv\! z_s\!-\!z_B$.

\subsection{Step 1: Computing \ \texorpdfstring{$\bar h(\bar n)$, $j(\bar n)$, $\bxiH(\bar n)$
}{h(n), j(n), xiH(n), xi	extasciicircum{}i	extsubscript{k}(n)} 
for the given pulse}
\label{WFA.a}

Given the pulse, we solve (\ref{e1}) for few hundreds values of $\bar n$, compute the  associated values of 
$\bar h(\bar n),j(\bar n),\bxiH(\bar n),\bar\xi_k^i(\bar n)$ 
via (\ref{defh}), (\ref{gamma^M(z_i)}), (\ref{Def_xi^0_k}), (\ref{period}) and interpolate the corresponding listplots; it takes a few seconds through our {\it Mathematica} code.  
In the the right  part of fig. \ref{4Steps} we plot  $E^z_{\scriptscriptstyle M}\sim j$ vs. the
plateau density $\bar n$ for the pulse of fig. \ref{graphsb}a.

\subsection{Step 2: Optimal 
plateau density \texorpdfstring{$\bar{n}$}{}}
\label{WFA.b}

If the 
length $z_i$ available for WFA fulfills $z_i\le \zM$
, by (\ref{gamma^M(z_i)}) the choice maximizing the energy growth for injected electrons along the plateau is \ $\bar n=\bar{n}^j\equiv$ the maximum point of $j(\bar n)$:
\be
\gammaM_i(z_i)\simeq\sqrt{j(\bar{n}^j)}\, z_i/\lambda.   \label{gamma^MM(z_i)}
\ee

\subsection{Step 3: Optimal linear downramp \texorpdfstring{$\widetilde{n_0}$}{}
}
\label{WFA.c}

Let $(\xi_{b},Z_{b})$ be the pair $(\xi,\!Z)$ with $z_{B}\!\le\! Z \!\le\! z_s$ and smallest $\xi$ such that  $\hat J(\xi,\!Z)\!=\!0$.  Since $d\xiH/dZ>0$ there,  by (\ref{pseudoper}) $\hat\Delta'(\xi_{b},\!Z_{b})>0$. For technical simplicity we approximate
\be
\xi_{b}\simeq\xi^1_{k_{b}}(Z_{b}), 
\label{approx_xib}
\ee
with the $k_{b}$ defined 
before
 (\ref{rate0}).  
 For $\xi\!>\!\xi_{b}$ a bunch of $Z\!\le\! Z_{b}$ electron sheets start to overshoot the ones lying ahead, breaking the part of the PW where they were located.
The  $Z_{b}$ electrons are the earliest to do, i.e. they are the FSIE. At each  $\xi\!>\!\xi_{b}$ 
their  sheet crosses a new electron sheet ahead that up to $\xi$ has evolved via (\ref{heq1}) and contributed to the (locally still unbroken) PW; hence it moves as a sheet of  test particles, and its motion 
$\hat P(\xi,\!Z_{b})$ fulfills (\ref{heq-test}).
Let $\xi_0\!>\!\xi_{b}$ be the `instant'  (if any) when $\hat z_e(\xi_0,\!Z_{b})\!=\! z_q$. 
For small $\xi\ge\xi_0$ 
$(\hat z_i,\hat s_i)\!\equiv\!\big(\hat z_e(\cdot,\!Z_{b}),\hat s(\cdot,\!Z_{b})\big)$ is given by
(\ref{test-motion}).
If the trapping condition (\ref{trap}) is fulfilled, this holds for all $\xi\ge\xi_0$,
at least as long as $z_i\le \zM$;
 hence the $Z_{b}$ sheet overshoots each $Z>Z_{b}$ sheet  
 for ever 
(because the repulsive electric forces  between these two electron sheets
 push the $Z_{b}$  sheet forward and $Z$ one backward) and becomes
 the fastest  one  trapped in a bucket of the PW. 
In order to satisfy (\ref{PhaseCond}),
$\hat P(\xi_0,z_q)=\bar P(\xi_0;\bar{n})$ must belong to the upper arch $\bar P_2\bar P_0$ of the cycle 
(fig. \ref{graphsb}c), 
where $s(\xi_0)>\1$.
Since $\xiH(Z_b)<\bar \xi_{{\scriptscriptstyle H}}(\bar{n})$,    at $\xi=\xi_{b}$ the $Z_{b}$  electrons have completed a number of cycles $k_{b}> k_2\equiv$ number of cycles completed by the plateau electrons. We require $k_2=k_{b}-1$ and 
$\bar P(\xi_0;\bar{n})\in \bar P_3\bar P_0$ in order to make $\xi_0\!-\!\xi_{b},z_s\!-\!Z_{b}$  as small as possible.

In the HR, for all $Z>0$ eqs (\ref{heq1}) and their solution depend on the behavior of $\widetilde{n_0}$ only in the interval $\I(Z)$.  Consequently,  injection and WFA of the $Z_b$ electrons depend on the behavior of $\widetilde{n_0}(z)$ only for $z\ge Z_{b}+\Dm(Z_{b})$. To minimize the beam-loading we choose $z_B\!=\!Z_{b}\!+\!\Dm\!(Z_{b})$.
Assuming  $\widetilde{n_0}(z)$ differentiable in $]z_B,z_s[$ 
 and fulfilling (\ref{SlowDensityVar}), and abbreviating   $n_{b}\!\equiv\!\widetilde{n_0}(Z_{b})$,
the first requirement approximately becomes
\be
z_B =Z_{b}+\oDm(n_b), \qquad\mbox{with} \quad \oDm(n_b)=-\sqrt{2\big[\bar{h}(n_b)\!-\!1\big]/Kn_b}.
\ee
Abbreviating \  $\Upsilon\!\equiv\!\widetilde{n_0}'(Z_{b})$,  $\delta Z\!\equiv\!z_s\!-\!Z_{b}$, \ the Taylor formula at order 
$O[(z\!-\!Z_{b})^2]$ gives
\be
\widetilde{n_0}(z)=n_b
+\Upsilon\, (z-Z_{b})\,, 
\qquad z_B\le z\le z_s. \label{Downramp}
\ee
For a linear downramp  this is exact
, and $\Upsilon\!=\!\frac{\bar{n}\!-\!n_{b}}{\delta Z}\!=\!\frac{\bar{n}\!-\!n_B}{\delta Z_{dr}}$. We adopt $n_{b},\delta Z$ as the unknown downramp parameters and 
bound their range requiring that:
 there is no WBDLPI;
$\bar P(\xi_0)$ belongs to the arch $\bar P_3\bar P_0$ (plotted in green in fig. \ref{graphsb}.c).
By Prop. 1 of \cite{FioTom26} this
is achieved  if \ $\xi_0\!-\!\xi_{b}\ll\bxiH$ \ and, abbreviating $r(\bar{n})\equiv\tfrac{\bar h(\bar{n})}{\sqrt{\bar h^2(\bar{n})-\1}}-1$,
\bea
 \tfrac 14 \bxiH(n_{b})-\DM(n_{b})
\: \le \: \delta Z \,r(n_{b}) \: \le \:  \tfrac12 \bxiH(\bar{n}) \:.
\label{deltaZbounds}
\eea
Let $\Xi:=\xi_0\!-\!\bar\xi^3_{k_2}
%
>0$. \ By  Proposition  2 in \cite{FioTom26},  we can approximately compute $\delta s\equiv s_{i0} - s(\xi_0)$  \ as a function of \ $n_{b},\delta Z$ \ 
using the (approximate) relations
\bea
\ba{l}
 s(\xi_0)=\sM\!-\!\frac{M\Xi^2}4\! \left(\!1\!-\!\frac {\1}{\sM^2}\!\right),
\quad\sM\!=\!\bar h(\bar{n})\!+\!\sqrt{\bar h^2(\bar{n})\!-\!1},
\quad\Xi=\frac12 \bxiH(\bar{n})\!-\! \delta Z\,r(\bar{n}),\\[6pt]
s_{i0}=C-\sqrt{C^2\!-\!1}, \quad 
C\!=\! \big[\delta Z\!+\!\oDM(\bar{n})\big]Kn_{b}\zeta\!+\!\bar h(n_{b}), \quad
 \zeta=\frac{\Xi}2\!\left(\!1\!-\! \frac {M\Xi^2}{3\sM^3}\!\right)\!\left(\!1\!-\!\frac {1}{\sM^2}\!\right).
\quad 
\ea 
\label{Calcolo_delta_s}
\eea

\medskip
Let $\Omega$ be  the set of  $(n_{b},\delta Z)$ satisfying (\ref{deltaZbounds}).
Step 3 consists in determining pairs $(n_{b},\delta Z)\in\Omega$  leading to $\delta s=-\1$, so that  (\ref{gamma^M(z_i)}) applies. In general these pairs make up a  line $\Lambda\subset\Omega$; changing the
point $(n_{b},\delta Z)\in \Lambda$ one can change $k_{b}$. Under our assumptions, inverting eq. (\ref{rate0}) and approximating $\frac{d\xiH}{dZ}(Z_b)\simeq\frac{\xiH(Z_b)-\bxiH(\bar{n})}{Z_b-z_s}\simeq\frac{\bxiH(\bar{n})-\bxiH(n_{b})}{\delta Z}$, we find
\bea
k_{b}\equiv k(Z_b)= \left[K_{b}\right],
\qquad\quad K_{b}\: \equiv \: \delta Z\: r(n_{b})/\big[\bxiH(\bar{n})-\bxiH(n_{b})\big].
\label{rate0inv}
\eea
Numerically, we find $\Lambda$ picking the points of  a mesh in $\Omega$ that via (\ref{Calcolo_delta_s}) lead to  $\delta s$ closest to $ -\1$. The $\Lambda$ for the pulse of fig. \ref{graphsb}.a was found  and displayed in \cite{FioTom26} (cf fig. 9 there).

\subsection{Step 4: Choosing the \texorpdfstring{$\widetilde{n_0}$}{}  upramp to prevent earlier WB}
\label{WFA.d}

We pick one of the $\infty$-ly many \cite{FioDeAFedGueJov22,FioDeNAkhFedJov23} 
$\widetilde{n_0}(z)$ growing from 0 to $n_B$ in an 
interval $0\!\le\!z\!\le\!z_B$  and preventing 
WB for $\xi\!<\!\xi_{b}$; 
a behaviour $\widetilde{n_0}(z)\simeq O(z^2)$  for small $z$ 
helps. The specific choice does not affect the 1st WB at the downramp and 
WFA of the FSIE.

\subsection{Step 5: Checking and  fine-tuning \texorpdfstring{$\widetilde{n_0}$}{}. 
}
\label{WFA.e}

Adopting the  determined $\widetilde{n_0}$ one finds the motion of the wake-field accelerated electrons solving eq. (\ref{heq1}a-\ref{Newheq1b}b) with IC (\ref{heq2})
numerically in $[0,\xi_f[$  (DP); for the $Z_b$ electrons this reduces to the simpler equations (\ref{heq1}), (\ref{heq-test}), (\ref{test-motion}) resp. in $[0,\xi_{b}]$,  $[\xi_{b},\xi_0]$, $[\xi_0,\xi_f[$. 
One finds in particular $Z_{b},\xi_{b},k_{b},F,...$ and can thus check how much they deviate from the values   predicted using the approximations of our procedure to solve the IP. By solving again the DP after small variations of  $\widetilde{n_0}$ around the first one can fine-tune the latter to further improve its effectiveness.
Finally, one checks the results via 1D PIC simulations with the determined input data.


\subsection{3D-effects}
\label{3Deffects}

Now assume that:
 i) the pulse is not a plane wave, but a Gaussian beam 
 with symmetry axis $\vec{z}$, same longitudinal phase and full-width-at-half-maximum $l'$ as in fig. \ref{graphsb}.a,
waist $w_0$ located at $z=0$, so that
the EM field  at $t=0$ and $\widetilde{n_0}$ do not significantly differ from the plane  case considered so far  (in particular, do not depend on $x,y$)
inside a cylinder $\C$ of axis $\vec{z}$, radius  $R\ll w_0$,
base at $z=0$, height $\zM \le \znd$, $\zM \ll z_R\equiv \pi w_{0}^{2}/\lambda$ (the Rayleigh length), for $ct\le \zM + 4 l'$. 
 Then, by causality,  our results hold strictly inside the causal cone (of axis $\vec{z}$, base radius $R$) trailing the pulse, and approximately in a neighbourhood thereof. In particular, if the pulse $\Bep(\xi)$ has maximum
at $\xi=l/2$, and
\be
w_0\:\gg\: R\:>\: \xi_{b}-l/2,\qquad R\:\gg\:
 |\Delta\bx^{{\scriptscriptstyle \perp}}_{e{\scriptscriptstyle M}}| \simeq
\left[\bar h\!+\!\sqrt{\bar h^2\!-\!1}\right] a_0\lambda/2\pi
\label{Rcond}
\ee
(
these inequalities exclude the {\it bubble regime} \cite{RosBreKat91,MorAnt96
}), then
 the $\bX\simeq(0,\!0,\!Z_{b})$ electrons  are injected in the PW and trail 
the pulse remaining in
that cone with the same maximal WFA for  $z\le \zM $, i.e. as far as the pulse  is not depleted nor diverges significantly. 

\section{
Discussion, conclusions, outlook}
\label{conclu}

\begin{figure}
\includegraphics[height=5cm]{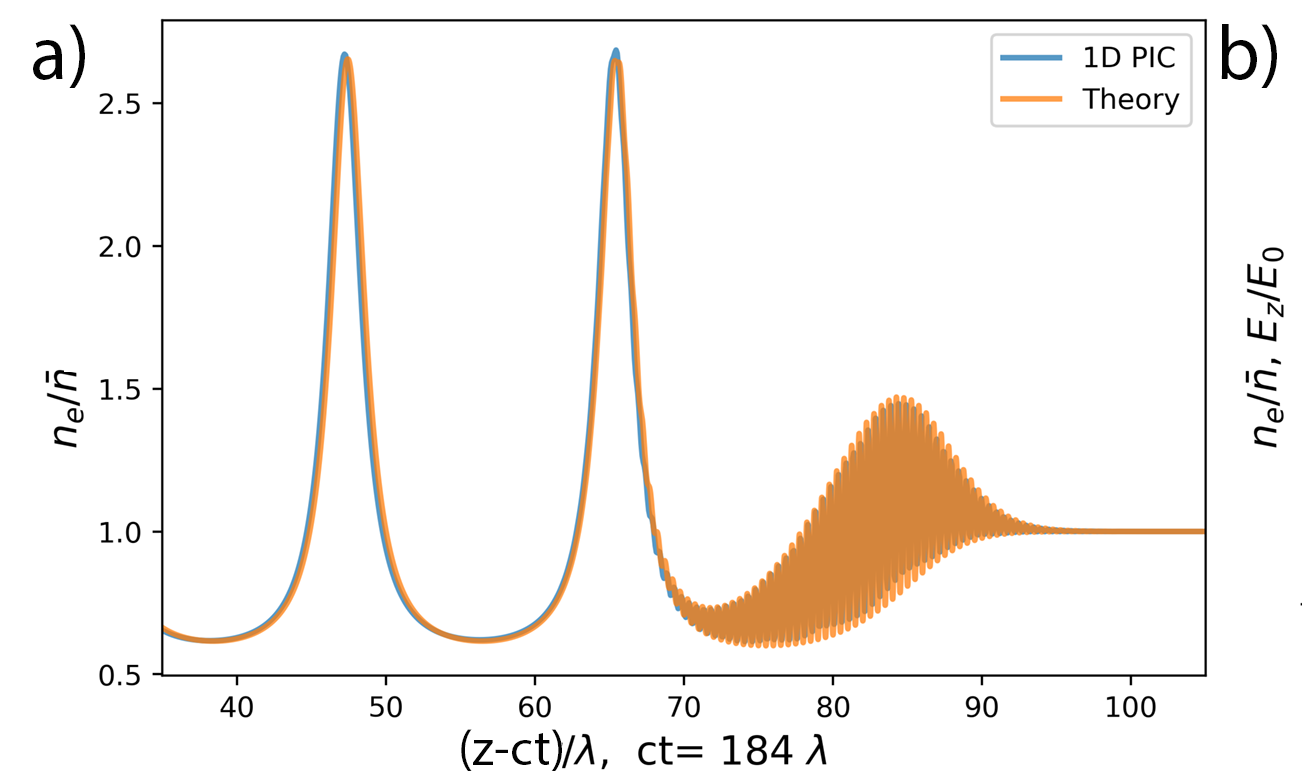}\hfill
\includegraphics[height=5cm]{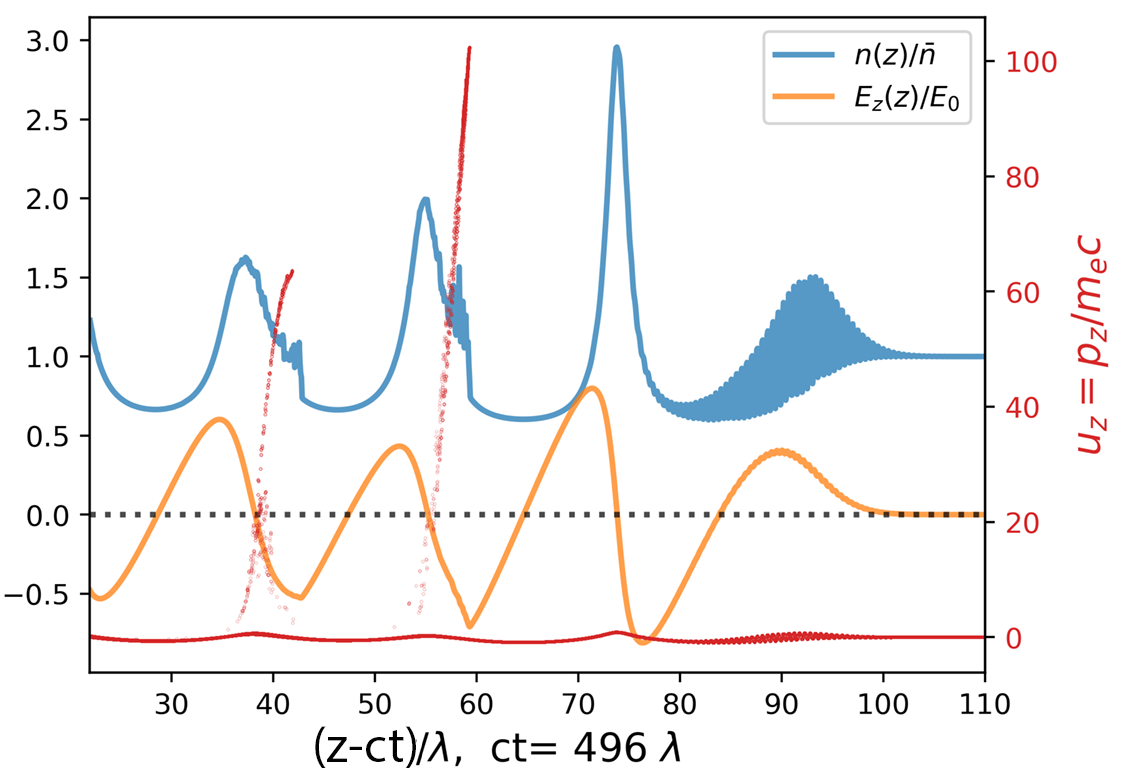}
\caption{1D equivalent FB-PIC simulations run with  the pulse of  fig. \ref{graphsb}a  and: a) a flat initial plasma density profile having  $\bar{n} = n_{cr}/268$; b)  the  initial density of fig. \ref{Worldlinescrossings-new_densita3}a. In a) we compare the semi-analytical results with the PIC simulation at $ct=184\lambda$, finding a very good matching between them. In  b) the blue, orange lines resp. show the normalized plasma density and accelerating field  at $ct=496\lambda$; moreover, we have plotted in red the longitudinal phase-space distribution of the simulated particles ($u^z$ scale on the right):  the two  very steep discontinuous red lines are due to plasma electrons self-injected  in the 2nd, 3rd buckets (from the right) and manifestly have maxima where $-E^z$ has, as foreseen by the theory; 
they are  responsible for the erosion of the 2nd, 3rd  blue peaks.   
}
\label{1DPIC}       
\end{figure}

\subsection{Sample application and comparison with PIC simulations}
\label{Applic}

\begin{figure}
\includegraphics[width=\textwidth]{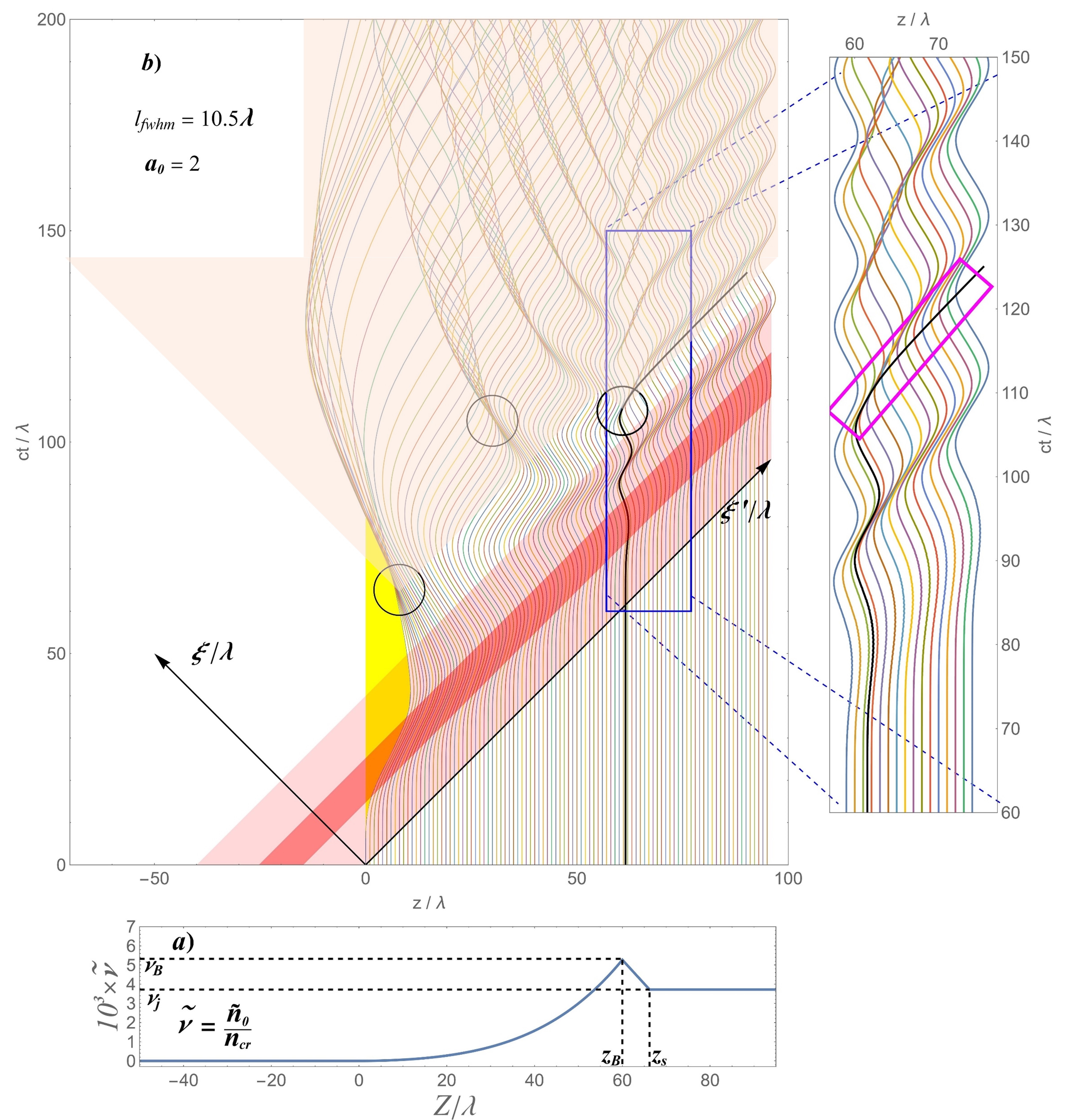}
\caption{ {\bf a}) \ Plot of the initial plasma density eq. (73) of \cite{FioTom26} - an  `optimal' one for the pulse of fig. \ref{graphsb}.a: \ $\bar{n} \!=\!\bar{n}^j\!=\!n_{cr}/268.8$,  
$(n_{b},\delta Z)=(1.32\,\bar{n},4.8\lambda)$, \ $z_B \!=\! 60\lambda$, \ $\delta Z_{dr}\!\equiv\! z_s\!-\!z_B \!=\! 6.2\lambda$,  $n_B\!=\!1.42\times \bar{n}^j$.  \ 
{\bf b}) \   Corresponding  solutions of (\ref{heq1}-\ref{heq2}) for $Z\!=\!0,\lambda,\!...,95\lambda$.
These curves are (the projections from Minkowski space onto the $z,ct$ plane  of) the
WLs of the corresponding $Z$ electrons, at least {\it outside} the light-orange shaded causal wedges having apexes at the earliest WBs (i.e. the first intersections of WLs, here encircled); inside the latter the WLs have to be found as solutions of the more general eqs. (\ref{Newheq1b}-\ref{heq2}), and hence might differ from the drawn curves. So far we have completely  solved (\ref{Newheq1b}-\ref{heq2})  only for the $Z_{b}$ electrons, and painted  the corresponding complete WL in black.  \ Here: $\xi'\equiv ct\!+\!z$; in the dark yellow region only ions are present; we have painted   in pink the support of $\Bep(ct\!-\!z)$  (considering $\Bep(\xi)\!=\!0$ outside $0\!<\!\xi\!<\!40\lambda$), in red the region where the modulating intensity 
is above half maximum, i.e. $-l'/2\!<\!\xi\!-\!20\lambda\!<\!l'/2$, with $l'
=10.5\lambda$; the pulse  can be considered ES [cf. (\ref{Lncond'})] if we consider  some $l_r\le 27\lambda$ as the pulse length, instead of $l=40\lambda$. \ \ \ 
   {\bf c})    \ Zoom of the blue box of b). \\}
\label{Worldlinescrossings-new_densita3}       
\end{figure}

In \cite{FioTom26} few optimal  initial density profiles with a linear downramp associated
to the laser pulse of fig. \ref{graphsb}.a have been determined; their plateau level is 
$\bar{n}^j\!=\!n_{cr}/268.8$.
One of these densities, eq. (73) of  \cite{FioTom26}, is depicted in fig. \ref{Worldlinescrossings-new_densita3} (panel a), together with
the electron WLs found solving the corresponding DP  (\ref{heq1}-\ref{heq2})  for $Z=0,\lambda,...,96\lambda$ (panels b,c).
As one can see, the earliest WB (w.r.t. `time' $\xi$) involves the electrons in the downramp; the
 $Z\!=\!Z_{b}$ electrons  (black WL), i.e. the FSIE, are trapped in the 2nd bucket of the PW 
with $\delta s\!=\!-0.984$.  In very good agreement with Step 3, they nearly fulfill (\ref{gamma^M(z_i)}-\ref{gamma^MM(z_i)}), hence 
have almost the largest possible WFA factor  (\ref{s_i^m<0|s_iz_i})  $F=0.286$ associated with this pulse. 
If $\lambda=0.8\mu$m, this leads to the very remarkable energy gain of
$1.82$GeV per cm.  
Correspondingly, eq.  (\ref{Rcond}a) takes the form \ $w_0\gg R>\xi_b-l/2\simeq 27\lambda\simeq 21\mu$m, while  eq. (\ref{Rcond}b) is already satisfied. Hence, if the pulse is a Gaussian beam with e.g. $w_0\ge w_{0m}\equiv 75\mu$m (cf. section \ref{3Deffects}), the motion of plasma electrons inside the causal cone of base radius $R=25\mu$m trailing the pulse, including the WFA of the FSIE, is practically the same as determined with the plane pulse, over a longitudinal distance $z\le \zM =400\mu$m. This estimate of $w_{0m}$ agrees with that obtained by PIC simulations.

The authors of \cite{FioTom26} have validated the optimization procedure 
and derived the  details of the corresponding WFAs  running first  PIC simulations with an equivalent 1D geometry (and the same input data), then quasi-3D  FB-PIC  simulations   \cite{FBPIC} with  the plane wave  replaced by more realistic Gaussian beams with various waists $w_0$. The latter simulations served to assess the usefulness of the model also with transverse effects included in the dynamics. 
As the analytical model assumes that the group laser pulse velocity in the plasma is $c$ and that no pulse shape modification occurs, the matching between 1D PIC simulations and the analytical results can be very accurate (see e.g. fig.\ref{1DPIC}-a for a constant  initial density) only for short propagation distances and in this case at least for about 400~$\lambda$. In figure  \ref{1DPIC}-b  we show a snapshot of the normalized electron density $n/\bar{n}$   (blue line) and electric field  $E^z/E_0$ (orange line; $E_0 = mc^2k_p/e=2\pi mc^2/e\bxiH(\bar{n})$ is the nonrelativistic wave-breaking limit for $E^z$), as well as the electron longitudinal phase space distribution (red dots) for the initial density profile of fig. \ref{Worldlinescrossings-new_densita3}-a;   $n/\bar{n}$ shows WBs, more precisely erosion of the 2nd, 3rd  PW peaks  (going leftwards) due to the electrons trapped (and wakefield accelerated) in the buckets. As predicted by the theory, those with highest $u^z$ (peaks of the steep red curves) and maxima of $-E^z$ have the same $z$ coordinates, i.e.  comove.

3D effects affect the pulse propagation, the wakefield excitation and the electron beam dynamics;  the 1D limit is reached as $w_0 \rightarrow \infty$. 
Fig.\ref{graphs3}-b shows a comparison  at selected time-steps  among the theoretically predicted maximum longitudinal momentum $u^z_{\scriptscriptstyle M}$  of the beam's particles (vs. $ct\sim z$)  in the 1D case and the corresponding results of quasi-3D simulations with different waists, for the initial density profile of fig. \ref{Worldlinescrossings-new_densita3}-a.  As it is apparent, the 1D analytical model maintains its level of accuracy in a 3D geometry with larger waist, thus setting a minimum normalized waist $k_p w_0\approx 50$ for the case analyzed here; moreover, the matching between the analytical results and the PIC simulation is perfect at the early stages of the beam acceleration, while the small, negative curvature of the 3D PIC related curve can be attributed to the dephasing of the electrons in the PW, which is moving at a speed $v_g=c\sqrt{1-\bar{n}/n_{cr}}$. This mechanism 
is not included in the model, which assumes the laser group velocity and hence the wakefield phase velocity equals $c$. Nevertheless, the model's predictions are very accurate at the early stages of the acceleration phase (at least until $ct\approx \zM =400\lambda$). 

\subsection{Conclusions and outlook}
\label{conclusions}

To summarize, here we have first considered the plane-symmetric problem  with a fixed pulse and presented a procedure by which  we can maximize the LWFA of the first  self-injected electrons (FSIE) in the plasma wave (PW) 
at the downramp during the early stages of their journey (i.e. for $z\le \zM $, see section \ref{planemodel}): i) by choosing the plateau level $\bar{n}$ as the unique value $\bar{n}^j$ associated to the pulse (sections \ref{WFA.b}, \ref{planeWFA}); ii) 
assuming a linear downramp for simplicity, by choosing the pair of 
parameters ($n_b,\delta Z$) featuring the downramp as a point in the set $\Lambda$  (section \ref{WFA.c}); iii) by choosing an upramp such that WBs involving upramp electrons cannot causally affect the WFA of the FSIE (section \ref{WFA.d}). Secondly, in section \ref{3Deffects} we have shown how to estimate conditions  and range of validity of the above predictions for more realistic 3D input data (e.g., a minimum waist for a transversely Gaussian-beam pulse).  Thereby, our analytical model can reliably predict outcomes in a specific range, offering a valuable tool for preliminary optimization of LWFA before costly  simulations or experiments. 
Its relevance and effectiveness could be further enhanced by combination with modern optimisation methods using data-driven techniques, such as Bayesian Optimization (see e.g. \cite{ShaEtAl20,JalEtAl21}) and machine-learning surrogate models, which are also very costly. In particular, our 4-step procedure could act as a strong, physics-based starting point for Bayesian optimisation, reducing the search space and improving efficiency.

\subsubsection*{Acknowledgments}

G. F. thanks Paolo Tomassini for fruitful discussions. Work done also within the activities of GNFM. 
Part of these results have been presented by G. F. at the International Conference WASCOM 2025.

\bibliographystyle{plain}
\bibliography{RicercheMat-Optimization}

\end{document}